%% file: main.tex
\documentclass[11pt,letterpaper]{article}

\newif\ifanonymous
\anonymousfalse

\input{preamble}

\title{Alphabet-Efficient Subspace Design Codes via Dimension-Free Adaptive Sampling}

\ifanonymous
\author{Anonymous Author(s)}
\else
\author{
Kuan Cheng\thanks{CFCS, School of Computer Science, Peking University. ckkcdh@pku.edu.cn.}
\and
Ruiyang Wu\thanks{CFCS, School of Computer Science, Peking University. wuruiyang@stu.pku.edu.cn.}
\and
Zihan Zhang\thanks{School of Computing and Data Science, The University of Hong Kong. zihanz@hku.hk.}
\and
Jiaqing Zhu\thanks{School of Electronics Engineering and Computer Science, Peking University. zhujiaqing@stu.pku.edu.cn.}
}
\fi

\date{}

\begin{document}

\hypersetup{pageanchor=false}
\maketitle
\thispagestyle{empty}

\input{sections/00_abstract}

\clearpage
\hypersetup{pageanchor=true}
\setcounter{page}{1}

\input{sections/01_intro}
\input{sections/02_prelim}
\input{sections/03_sampling}
\input{sections/04_main_proof}
\input{sections/app_tanner_eps3}
\section*{AI disclosure}
The authors formulated the problem on November~30, 2026, inspired by the sampling structure in the AEL construction, and obtained Theorem~\ref{thm:main} on December~2, 2026, using ChatGPT-6.2-Astra. Subsequently, the authors played the decisive role in analyzing, refining, and simplifying the proof, with supplementary assistance from Gemini Neon and ChatGPT-6.2-Astra. Gemini Neon and ChatGPT-6.3-Astra also assisted with the writing and exposition of the manuscript. All mathematical arguments, proofs, and claims in this paper have been independently verified by the authors, who take full responsibility for its contents.

\input{sections/references}
\clearpage

\end{document}

%% file: preamble.tex
\usepackage[T1]{fontenc}
\usepackage{lmodern,microtype}
\usepackage[letterpaper,margin=1in]{geometry}
\usepackage{amsmath,amssymb,amsthm,mathtools,booktabs,array,tabularx}
\usepackage[dvipsnames]{xcolor}
\usepackage[colorlinks=true,linkcolor=MidnightBlue,citecolor=MidnightBlue,urlcolor=MidnightBlue,bookmarksnumbered=true]{hyperref}

\newtheorem{theorem}{Theorem}[section]
\newtheorem{lemma}[theorem]{Lemma}

\newtheorem{claim}[theorem]{Claim}
\theoremstyle{definition}
\newtheorem{definition}[theorem]{Definition}
\theoremstyle{remark}

\newcommand{\F}{\mathbb{F}}
\newcommand{\E}{\mathbb{E}}
\newcommand{\Enc}{\mathsf{Enc}}
\newcommand{\EncOut}{\mathsf{Enc}_{\mathrm{out}}}
\newcommand{\EncIn}{\mathsf{Enc}_{\mathrm{in}}}
\newcommand{\EncAEL}{\mathsf{Enc}_{\mathrm{AEL}}}
\newcommand{\EncOutC}[1]{\mathsf{Enc}_{\mathrm{out},#1}}
\newcommand{\EncInC}[1]{\mathsf{Enc}_{\mathrm{in},#1}}
\newcommand{\EncAELC}[1]{\mathsf{Enc}_{\mathrm{AEL},#1}}
\DeclareMathOperator{\spn}{span}
\DeclareMathOperator{\Bin}{Bin}
\DeclareMathOperator{\rank}{rank}
\DeclareMathOperator{\im}{im}

\DeclareMathOperator{\Var}{Var}

\DeclareMathOperator{\Sub}{Sub}

\makeatletter
\renewcommand{\paragraph}{\@startsection{paragraph}{4}{\z@}%
  {2.6ex \@plus 0.8ex \@minus .2ex}{-1em}{\normalfont\normalsize\itshape}}
\makeatother

\hypersetup{
  pdfsubject={Explicit subspace design codes with linear alphabet dimension},
  pdftitle={Explicit Subspace Design Codes with Linear Alphabet Dimension}
}
\ifanonymous
  \hypersetup{pdfauthor={}}
\else
  \hypersetup{pdfauthor={Kuan Cheng, Ruiyang Wu, Zihan Zhang, Jiaqing Zhu}}
\fi

%% file: sections/00_abstract.tex
\begin{abstract}

Subspace design codes provide a unified way to transfer local properties of random linear codes to explicit constructions. An \(\mathbb F_q\)-additive code \(C\subseteq(\mathbb F_q^m)^n\) is a \((\tau,r)\)-subspace design code if, for every subspace \(A\le C\) of dimension at most \(r\), the subspace of codewords in \(A\) vanishing at a uniformly random coordinate has expected dimension at most \(\tau\dim A\).

For every prime power \(q\), integer \(r\ge 1\), and \(R,\varepsilon>0\) with \(R+\varepsilon<1\), we construct explicit \((R+\varepsilon,r)\)-subspace design codes of rate at least \(R\) and arbitrarily large block length with alphabet dimension
\[
m=O\!\left(\frac{r}{\varepsilon^3}\right),
\]
where the implied constant is absolute. This resolves an open question of Goyal, Guruswami, and Hsieh (FOCS'26), whose construction achieves \(m=q^{r^2}\operatorname{poly}(r,1/\varepsilon)\). For fixed \(q,R,\varepsilon\), our result reduces the alphabet size from doubly exponential to singly exponential in \(r\), matching the random-code benchmark \(m=O(r/\varepsilon)\) up to a factor of \(O(\varepsilon^{-2})\).

Our construction uses a single application of the Alon–Edmonds–Luby (AEL) framework with a Tanner outer code and a biregular bipartite graph. Our key technical ingredient is a dimension-free adaptive sampling lemma for subspaces, which controls the average normalized intersection with a test subspace chosen after observing all the samples, with no dependence on the ambient dimension or field size. By reversing the direction of sampling in the AEL analysis and coupling the local checks of the Tanner code with the inner encoder, we obtain a right degree of \(O(\varepsilon^{-2})\), yielding the claimed alphabet dimension.

\end{abstract}

%% file: sections/01_intro.tex
\section{Introduction}\label{sec:intro}
A central goal of coding theory is to construct explicit error-correcting codes over \emph{constant-sized} alphabets (independent of the block length $n$) that match certain combinatorial behavior of random linear codes. Over the past decade, a single linear-algebraic condition---the \emph{subspace design property}---has emerged as a unifying engine behind this goal. For an $\F_q$-additive code $C \subseteq (\F_q^m)^n$ (an $\F_q$-linear subspace of $(\F_q^m)^n$), we say that $C$ is a \emph{$(\tau, r)$-subspace design code}~\cite{BCDZ26b,GGH26} if every $\F_q$-subspace $A \subseteq C$ of dimension at most $r$ satisfies
\begin{equation}\label{eq:intro-sd}
  \frac{1}{n}\sum_{i=1}^n \dim A_i \;\le\; \tau \dim A,
  \qquad \text{where } A_i = \{c \in A : c_i = 0\}.
\end{equation}
At $r = 1$,~\eqref{eq:intro-sd} says that every nonzero codeword vanishes on at most a $\tau$ fraction of coordinates, i.e., relative minimum distance at least $1 - \tau$.

\paragraph{From list decoding to subspace design codes.}
Guruswami and Xing~\cite{GX13} introduced subspace designs to reduce the list size in algebraic list decoding. Guruswami and Kopparty~\cite{GK16} gave the first explicit constructions and showed that folded Reed--Solomon and univariate multiplicity codes form near-optimal subspace design codes ($\tau \le R + \varepsilon$). Chen and Zhang~\cite{CZ25} later used this property directly to prove that both families achieve average-radius list-decoding capacity with optimal-order list size $O(1/\varepsilon)$. More recently, Brakensiek, Chen, Dhar, and Zhang~\cite{BCDZ26b,BCDZ26a} unified near-optimal subspace design codes with the \emph{local coordinate-wise linear (LCL)} properties of Levi, Mosheiff, and Shagrithaya~\cite{LMS25}: every $(R + \varepsilon, r)$-subspace design code universally inherits all $r$-LCL thresholds of random linear codes, yielding optimal list decoding, list recovery, curve decoding~\cite{GG26a}, and explicit subspace evasive sets~\cite{BCC+26}.

\paragraph{The alphabet question.}
Classical algebraic constructions of subspace design codes require alphabets growing with $n$~\cite{GR08,GK16,AGG26}, whereas random $\F_q$-additive codes achieve $\tau \le R + \varepsilon$ over constant alphabets with alphabet dimension $m = O(r/\varepsilon)$~\cite{BCDZ26b}. Answering an open question of~\cite{BCDZ26b}, Goyal, Guruswami, and Hsieh (GGH)~\cite{GGH26} gave the first explicit constant-alphabet subspace design codes for all $q, R, r, \varepsilon$ via the Alon--Edmonds--Luby (AEL) framework~\cite{AEL95}, achieving
\[
  m \;=\; q^{r^2}\operatorname{poly}(r, 1/\varepsilon),
\]
an alphabet of size $Q = q^m = \exp(\exp(\Theta_q(r^2)))$ doubly exponential in $r$. Jeronimo and Shagrithaya~\cite{JS26b} subsequently showed that the LCL derandomization framework of~\cite{JS26a} recovers constant-alphabet subspace design codes with the same coarse $q^{O(r^2)}$ dependence on $r$. Meanwhile, Liu~\cite{Liu26} obtained $m = O(r)$ from algebraic geometry codes, but for fixed $q, R$ the guaranteed gap $\tau - R$ approaches $1 - R$ as $r$ grows.

The $q^{r^2}$ blowup in~\cite{GGH26} comes from a union bound over all $q^{\Theta(r^2)}$ test subspaces and inflates the graph degree---and hence $m$---to $q^{r^2}\operatorname{poly}(r, 1/\varepsilon)$. This left an open question of~\cite{GGH26}: \emph{can explicit constant-alphabet subspace design codes achieve $m = O_{q,R,\varepsilon}(r)$---linear in $r$, and hence single-exponential alphabet size $q^{O(r)}$---for every prescribed rate $R$ and gap $\varepsilon$?}

\subsection{Main result}\label{sec:main-result}

We answer this question affirmatively, eliminating all dependence on the base field size $q$.

\begin{theorem}[Subspace design codes with linear alphabet dimension]\label{thm:main}
Let $q$ be an arbitrary prime power, let $r \ge 1$ be an integer, and let $R, \varepsilon > 0$ satisfy $R + \varepsilon < 1$. There is a deterministic construction of an infinite family of $\F_q$-additive $(R+\varepsilon, r)$-subspace design codes $C \subseteq (\F_q^m)^n$ of unbounded block length and rate at least $R$, where
\begin{equation}\label{eq:main-m}
  m \;=\; O\!\left(\frac{r}{\varepsilon^3}\right).
\end{equation}
For fixed $q, r, R, \varepsilon$, construction and encoding take polynomial time in $n$, with finite parameter-dependent preprocessing.
\end{theorem}

Table~\ref{tab:main-comparison} places Theorem~\ref{thm:main} beside the random-code benchmark and the previous constant-alphabet construction. Tracking the parameters of~\cite{GGH26} gives $m = O(r q^{r^2} / \varepsilon^4)$. Thus, for fixed $q, R, \varepsilon$, our bound reduces the alphabet dimension from exponential in $r^2$ to linear in $r$, and reduces the alphabet size from doubly exponential to single exponential $Q = q^m = q^{O(r/\varepsilon^3)}$. The random-code benchmark is $m = O(r/\varepsilon)$~\cite{BCDZ26b}.

\begin{table}[h]
\centering\small
\renewcommand{\arraystretch}{1.18}
\begin{tabularx}{\textwidth}{@{}Xll@{}}
\toprule
Construction & Alphabet dimension $m$ & Dependence on $r$ \\
\midrule
Random additive codes~\cite{BCDZ26b} & $O(r/\varepsilon)$ & Linear \\
GGH~\cite{GGH26} & $O(r q^{r^2} / \varepsilon^4)$ & Exponential in $r^2$ \\
This work (GGH outer code) & $O(r/\varepsilon^4)$ & Linear \\
This work (Tanner outer code) & $O(r/\varepsilon^3)$ & Linear \\
\bottomrule
\end{tabularx}
\caption{Alphabet-dimension bounds for rate-$R$, $(R+\varepsilon, r)$-subspace design codes over $\F_q^m$. The last column fixes $q, R, \varepsilon$. All explicit constructions work at unbounded block lengths with parameters independent of the block length.}\label{tab:main-comparison}
\end{table}

\paragraph{Black-box coding consequences.}
Because Theorem~\ref{thm:main} preserves the full $(R+\varepsilon, r)$-subspace design guarantee, it plugs directly into existing reductions~\cite{CZ25,BCDZ26b,BCDZ26a,GG26a,BCC+26,GGH26}. In particular, taking $q = 2$ and $r = \Theta(1/\varepsilon)$ yields capacity-achieving average-radius list-decodable codes with optimal-order list size $O(1/\varepsilon)$ over an alphabet of size $2^{O(\varepsilon^{-4})}$. Taking $r = \Theta(\ell/\varepsilon)$ yields capacity-achieving list recovery with list size $\ell^{O_R(1/\varepsilon)}$ ($\ell \ge 2$) over an alphabet of size $2^{O(\ell/\varepsilon^4)}$, and similarly reduces the constant alphabets for universal $r$-LCL derandomization, curve decoding, and subspace evasive sets to single exponential in $r$.

\paragraph{Concurrent work.}

In a concurrent and independent work, Jeronimo [Jer26] constructed explicit \(\mathbb F_2\)-additive \((R+\varepsilon,r)\)-subspace design codes achieving the same alphabet dimension \(m=O(r/\varepsilon^3)\), with near-linear-time construction and encoding. Our result achieves this bound uniformly over all finite fields \(\mathbb F_q\), with an absolute implied constant. The two constructions also differ conceptually. Jeronimo first applies the AEL construction twice to obtain a preliminary subspace design code and then introduces auxiliary measurements to achieve linear dependence on \(r\). Our dimension-free adaptive sampling lemma allows us to achieve the same bound directly through a single application of AEL with a Tanner outer code.

\subsection{Where the barrier came from: the degree in AEL}\label{sec:intro-barrier}

We briefly recall the Alon--Edmonds--Luby (AEL) construction~\cite{AEL95}. It combines three ingredients: an outer code, an inner code, and a $(d, t)$-biregular bipartite graph $G = (V_{\mathrm{L}}, V_{\mathrm{R}}, E)$ with $|V_{\mathrm{L}}| = N$, $|V_{\mathrm{R}}| = n'$, and $Nd = n't$. The outer and inner encoders are linear maps
\[
  \EncOut : \F_q^K \longrightarrow (\F_q^k)^N
  \qquad\text{and}\qquad
  \EncIn : \F_q^k \longrightarrow (\F_q^s)^d.
\]
Each left vertex corresponds to a coordinate of the outer code. Its outer symbol is encoded by $\EncIn$, and the resulting $d$ symbols in $\F_q^s$ are placed on its incident edges, one per edge. Each right vertex then collects the $t$ symbols on its incident edges into a single output symbol in $\F_q^{st}$. This yields an encoder $\EncAEL : \F_q^K \to (\F_q^m)^{n'}$ with alphabet dimension and rate
\begin{equation}\label{eq:intro-ael-params}
  m \;=\; s t,
  \qquad\qquad
  R(C_{\mathrm{AEL}}) \;=\; \frac{K}{mn'} \;=\; \frac{K}{kN}\cdot\frac{k}{sd} \;=\; R_{\mathrm{out}} R_{\mathrm{in}}.
\end{equation}
Crucially, the left degree $d$ controls the block length of the inner code, whereas the right degree $t$ controls the output alphabet dimension.

\paragraph{The spectral bottleneck in GGH.}
Goyal, Guruswami, and Hsieh (GGH)~\cite{GGH26} instantiate the AEL framework with a finite-length inner subspace design code, a high-rate outer code of positive relative distance $\delta_{\mathrm{out}}$, and a $d$-regular bipartite $\nu$-spectral expander (so $d = t$). The main challenge in their analysis is to show that the subspace design property of the inner code is preserved under the AEL construction up to a small additive loss $\Theta(\varepsilon)$. At a high level, their argument reduces a violation of the subspace design property of the AEL code to a discrepancy between local and global averages of certain subspace-intersection statistics.

More precisely, the right vertices are assigned output row spaces $W_1, \dots, W_{n'}$ of a common dual space $V = A^*$ of dimension at most $r$. For every nonzero subspace $U \subseteq V$, consider the normalized intersection statistic
\[
  f_U(Z) \;=\; \frac{\dim(U \cap Z)}{\dim U}.
\]
For any fixed $U$, spectral expansion gives
\[
  \Pr_{j \in V_{\mathrm{L}}}\bigl[\,|\E_{i \sim j} f_U(W_i) - \E_{i \in V_{\mathrm{R}}} f_U(W_i)| > \varepsilon\,\bigr]
  \;\le\; \frac{\nu^2}{\varepsilon^2},
\]
where $i \sim j$ denotes a uniformly random neighbor of $j$. The crucial difficulty is that the subspace $U$ witnessing a discrepancy may depend on the left vertex $j$. Consequently, the argument requires simultaneous control over all nonzero subspaces $U \subseteq V$ at all but a $\delta_{\mathrm{out}}$ fraction of the left vertices. Since an $r$-dimensional vector space over $\F_q$ has at most $q^{r^2}$ subspaces, a union bound gives
\[
  \Pr_{j \in V_{\mathrm{L}}}\!\left[\,\max_{\{0\} \ne U \subseteq V} |\E_{i \sim j} f_U(W_i) - \E_{i \in V_{\mathrm{R}}} f_U(W_i)| > \varepsilon\,\right]
  \;\le\; \frac{q^{r^2} \nu^2}{\varepsilon^2}.
\]
To make this probability smaller than $\delta_{\mathrm{out}}$, their analysis imposes the spectral requirement
\[
  \nu \;<\; \varepsilon\sqrt{\delta_{\mathrm{out}}}\, q^{-r^2/2}.
\]
Even with a near-Ramanujan graph satisfying $\nu = \Theta(1/\sqrt{d})$, this forces $d = t = \Theta(q^{r^2} / (\varepsilon^2 \delta_{\mathrm{out}}))$. Taking $\delta_{\mathrm{out}} = \Theta(\varepsilon)$ and an inner alphabet dimension $s = \Theta(r/\varepsilon)$ yields $m = sd = O(r q^{r^2} / \varepsilon^4)$.

\paragraph{Why all biregular graphs fall short.}
Since only the right degree $t$ enters the output alphabet dimension $m = st$, a natural hope is to replace the $d$-regular expander in~\cite{GGH26} with a $(d, t)$-biregular graph having $d \gg t$. However, once each right-side subspace $W_i$ can depend on its $t$ left neighbors, \emph{no} biregular graph can achieve linear alphabet dimension under this left-to-right test.

To see why, fix $V = \F_q^r$ and assign each left vertex $j \in V_{\mathrm{L}}$ an independent uniform coordinate axis $U_j \in \{\spn\{e_1\}, \dots, \spn\{e_r\}\}$, so $f_{U_j}(W_i) = \mathbf{1}_{U_j \subseteq W_i}$. Fix a right vertex $i \in V_{\mathrm{R}}$, let $C_k$ count the number of $\spn\{e_k\}$ in its $t$ left neighbors, and let $W_i = \spn\{e_k : C_k > t/r\}$. Comparing the local average over $i$'s neighbors with the global average over $V_{\mathrm{L}}$ gives
\[
  \underbrace{\frac{1}{t}\sum_{j \sim i} f_{U_j}(W_i)}_{\text{local average}}
  \;=\; \underbrace{\frac{\dim W_i}{r}}_{\text{global average}}
  \;+\; \underbrace{\frac{1}{t}\sum_{k=1}^r (C_k - t/r)_+}_{\text{discrepancy}}.
\]
Each $C_k$ fluctuates around $t/r$ by $\Theta(\sqrt{t/r})$ (for $t \ge r$), so the discrepancy term has expectation $\Theta(r\sqrt{t/r}/t) = \Theta(\sqrt{r/t})$. Averaging over all edges gives $\E_{j \in V_{\mathrm{L}}}[\E_{i \sim j} f_{U_j}(W_i) - \E_{i \in V_{\mathrm{R}}} f_{U_j}(W_i)] = \Omega(\sqrt{r/t})$. Keeping this discrepancy below $\varepsilon$ therefore forces $t = \Omega(r/\varepsilon^2)$, and hence $m = st = \Omega(r^2/\varepsilon^3)$, for \emph{every} biregular graph.

\subsection{Our new idea: sampling from right to left}\label{sec:intro-ideas}

The coordinate-axis example above is a \emph{worst-case} barrier: it assigns each left vertex a $1$-dimensional test subspace $U_j \subseteq V$ (with $\dim V = a \le r$), whose mean rank density $p := \frac{1}{a}\E_{j \in V_{\mathrm{L}}}[\dim U_j]$ is only $1/r$, forcing a relative discrepancy of $\Omega(\sqrt{r/t}) = \Omega(1/\sqrt{pt})$. In our construction, however, we instantiate the outer code $C_{\mathrm{out}}$ with a high-rate $(1 - \Theta(\varepsilon), r)$-subspace design code from Goyal, Guruswami, and Hsieh~\cite{GGH26}. Letting $U_j \subseteq V = A^*$ denote the row space of the $j$-th outer coordinate on a test subspace $A$ of dimension $a \le r$, the outer subspace design property guarantees that $(U_j)_{j \in V_{\mathrm{L}}}$ has mean rank density $p = \Omega(\varepsilon)$, independently of $r$.

This enables two conceptual shifts from the left-to-right analysis of~\cite{GGH26}. First, rather than demanding concentration at each left vertex $j \in V_{\mathrm{L}}$ for every worst-case subspace $U \subseteq V$, we directly track the edge average $\frac{1}{a}\E_{(j,i) \in E}\dim(U_j \cap W_i)$ over the actual outer-code subspaces $U_j$. Second, we swap the roles of the two sides: the global family $(U_j)_{j \in V_{\mathrm{L}}}$ becomes the sampled distribution (each right vertex $i$ draws $t$ left neighbors $U_j$ from it), while the right-side subspace $W_i \subseteq V$ becomes an \emph{adaptive worst-case test} chosen after observing those $t$ samples.

Suppose first that each right vertex independently draws $t$ uniform samples $\mathbf{U}_1, \dots, \mathbf{U}_t$ from $(U_j)_{j \in V_{\mathrm{L}}}$, and assume for the moment that $\mathbf{U}_1$ is \emph{balanced}, meaning $\E_{\mathbf{U}_1}[\dim(\mathbf{U}_1\cap W)] \le p\dim W$ for every fixed $W \subseteq V$ (we remove both assumptions below). In such case, even when $W \subseteq V$ is chosen after observing $\mathbf{U}_1, \dots, \mathbf{U}_t$, we show that 
\begin{equation}\label{eq:intro-indep}
  \frac{1}{a}\,\E\!\left[\max_{W \subseteq V}\left(\frac{1}{t}\sum_{\ell=1}^t \dim(\mathbf{U}_\ell \cap W) - p \dim W\right)\right]
  \;\le\; \frac{1}{2}\sqrt{\frac{p(1-p)}{t}},
\end{equation}
with zero dependence on $a$ or $q$ and without any union bound over the $q^{O(r^2)}$ choices of $W$.

\paragraph{Random subspaces behave like random subsets.}
Why should such a dimension-free bound hold despite the maximum over $q^{O(r^2)}$ subspaces? Consider first the analogous problem for independent random \emph{subsets} $\mathbf{U}_1, \dots, \mathbf{U}_t \subseteq [a]$ in which every element $x \in [a]$ appears with marginal probability $\Pr[x \in \mathbf{U}_\ell] = p$. Letting $\mathbf{C}_x := |\{\ell \in [t] : x \in \mathbf{U}_\ell\}| \sim \Bin(t, p)$ count how many draws contain $x$, the maximum over all $2^a$ subsets $W \subseteq [a]$ decouples completely coordinate-by-coordinate:
\[
  \frac{1}{a}\max_{W \subseteq [a]}\left(\frac{1}{t}\sum_{\ell=1}^t |\mathbf{U}_\ell \cap W| - p|W|\right)
  \;=\; \frac{1}{at}\sum_{x=1}^a (\mathbf{C}_x - tp)_+,
\]
attained by taking $W = \{x \in [a] : \mathbf{C}_x > tp\}$. By linearity of expectation alone, its expectation is $\frac{1}{t}\E(\mathbf{X} - tp)_+ \le \frac{1}{2}\sqrt{p(1-p)/t}$ for $\mathbf{X} \sim \Bin(t, p)$---independent of $a$, with no union bound over the $2^a$ choices of $W$.

For subspaces of $V = \F_q^a$, balance is the natural analogue of uniform marginals $\Pr[x \in \mathbf{U}_\ell] = p$, but unlike subsets there is no common basis that simultaneously diagonalizes $\mathbf{U}_1, \dots, \mathbf{U}_t$ and the adaptive choice of $W$. To see how the proof works, observe that in the set case the tail sum $\sum_{x=1}^a (\mathbf{C}_x - k)_+$ equals $\sum_{\iota > k} |\mathbf{S}_\iota|$, where $\mathbf{S}_\iota = \{x \in [a] : \mathbf{C}_x \ge \iota\}$. For subspaces, we build a linear-algebraic analogue. For any two subspaces $S, U \subseteq V$, the map $(S, U) \mapsto (S + U, S \cap U)$ produces a nested pair with the same total dimension $\dim S + \dim U$, and by the modular dimension identity,
\[
  \dim(S \cap W) + \dim(U \cap W)
  \;\le\; \dim\bigl((S + U) \cap W\bigr) + \dim\bigl((S \cap U) \cap W\bigr)
\]
for every $W \subseteq V$. Applying this map iteratively merges $(\mathbf{U}_1, \dots, \mathbf{U}_t)$ into a single descending chain $\mathbf{S}_1 \supseteq \cdots \supseteq \mathbf{S}_t$ satisfying
\[
  \sum_{\ell=1}^t \dim(\mathbf{U}_\ell \cap W)
  \;\le\; \sum_{\iota=1}^t \dim(\mathbf{S}_\iota \cap W)
  \;\le\; k \dim W + \sum_{\iota > k} \dim \mathbf{S}_\iota
\]
for every $W \subseteq V$ and every integer $k \in \{0, \dots, t\}$. Moving $k \dim W$ to the left eliminates $W$ completely, leaving only the tail dimension $\mathbf{H}_t(k) := \sum_{\iota > k} \dim \mathbf{S}_\iota$, which satisfies $\E\mathbf{H}_t(k) \le a\,\E(\mathbf{X} - k)_+$. Interpolating to $k = tp$ and dividing by $at$ then recovers~\eqref{eq:intro-indep}.

\paragraph{Derandomization.}
To derandomize the $t$ independent uniform draws $\mathbf{U}_1, \dots, \mathbf{U}_t$, we want, for any target error $\delta > 0$, a $(d, t)$-biregular graph $G = (V_{\mathrm{L}}, V_{\mathrm{R}}, E)$ satisfying
\begin{equation}\label{eq:intro-derand}
\begin{aligned}
  &\frac{1}{a}\,\E_{i \in V_{\mathrm{R}}}\!\left[\max_{W \subseteq V}\left(\frac{1}{t}\sum_{j \sim i}\dim(U_j \cap W) - p\dim W\right)\right] \\
  &\qquad\le\; \frac{1}{a}\,\E\!\left[\max_{W \subseteq V}\left(\frac{1}{t}\sum_{\ell=1}^t\dim(\mathbf{U}_\ell \cap W) - p\dim W\right)\right] + \delta.
\end{aligned}
\end{equation}
We construct $G$ by a simple two-step sampling procedure on an explicit $D$-regular spectral expander $H$ over $V_{\mathrm{L}}$ (e.g.,~\cite{Alo21}), where $D$ is a sufficiently large constant. First, choose a uniformly random \emph{center} $x \in V_{\mathrm{L}}$ and restrict attention to its $D$-element neighborhood $N_H(x)$; by spectral expansion, the distribution of $U_j$ on $N_H(x)$ already closely approximates the global distribution over $V_{\mathrm{L}}$ for almost every $x$. Second, sample $t$ independent uniform vertices $j_1, \dots, j_t$ from $N_H(x)$. Turning this two-step sampler into a bipartite graph $G$ simply takes each right vertex to be a tuple $(x, j_1, \dots, j_t) \in V_{\mathrm{R}}$ with $x \in V_{\mathrm{L}}$ and $j_1, \dots, j_t \in N_H(x)$, connected to $j_1, \dots, j_t \in V_{\mathrm{L}}$. In this graph, $D$---and hence the left degree $d = t D^t$---absorbs the entire dependence on $\delta$ and on the number of subspaces of $\F_q^r$, while the right degree remains $t$.

Taking $\delta < \sqrt{p/t}$ and combining~\eqref{eq:intro-indep} with~\eqref{eq:intro-derand} yields, for every balanced $(U_j)_{j \in V_{\mathrm{L}}}$ and any choice of right-side subspaces $(W_i)_{i \in V_{\mathrm{R}}}$,
\begin{equation}\label{eq:intro-balanced-graph}
\begin{aligned}
  \frac{1}{a}\,\E_{(j,i) \in E}\dim(U_j \cap W_i)
  &\;\le\; p\,\E_{i \in V_{\mathrm{R}}}\frac{\dim W_i}{a} + \frac{1}{a}\,\E_{i \in V_{\mathrm{R}}}\!\left[\max_{W \subseteq V}\left(\frac{1}{t}\sum_{j \sim i}\dim(U_j \cap W) - p\dim W\right)\right] \\
  &\;\le\; p\,\E_{i \in V_{\mathrm{R}}}\frac{\dim W_i}{a} + O\!\left(\sqrt{\frac{p}{t}}\right).
\end{aligned}
\end{equation}

\paragraph{Removing the balance assumption.}
In general, the uniform distribution over $(U_j)_{j \in V_{\mathrm{L}}}$ need not be balanced. Returning to the random-subset example above, when elements $x \in [a]$ have unequal marginal probabilities $p_x$ (averaging to $p$), each element contributes at most $p_x \Pr_i[x \in W_i] + O(\sqrt{p_x/t})$, so averaging over $x \in [a]$ gives
\[
  \frac{1}{a}\,\E_{(j,i) \in E}|U_j \cap W_i|
  \;\le\; \frac{1}{a}\sum_{x=1}^a p_x \Pr_i[x \in W_i] + O\!\left(\sqrt{\frac{p}{t}}\right)
  \;\le\; p \cdot \max_{\emptyset \ne T \subseteq [a]}\frac{\E_i |W_i \cap T|}{|T|} + O\!\left(\sqrt{\frac{p}{t}}\right),
\]
where the maximum is attained at a singleton $T = \{x\}$ maximizing $\Pr_i[x \in W_i]$.
For subspaces, iteratively peeling off a sequence of nested subspaces of maximum intersection density (so that successive quotients are balanced) yields the exact analogous bound:
\begin{equation}\label{eq:intro-rhs}
  \frac{1}{a}\,\E_{(j,i) \in E}\dim(U_j \cap W_i)
  \;\le\; p \cdot \max_{\{0\} \ne T \subseteq V}\frac{\E_i \dim(W_i \cap T)}{\dim T} + O\!\left(\sqrt{\frac{p}{t}}\right).
\end{equation}

\paragraph{Putting the pieces together.}
By the $(R + O(\varepsilon), r)$-subspace design property of the inner code, averaging over edges gives $\frac{1}{a}\,\E_{(j,i) \in E}\dim(U_j \cap W_i) \ge (1 - R - O(\varepsilon))p$. Combining this with~\eqref{eq:intro-rhs} and dividing by $p$ yields
\[
  \max_{\{0\} \ne T \subseteq V}\frac{\E_i \dim(W_i \cap T)}{\dim T}
  \;\ge\; 1 - R - O(\varepsilon) - O\!\left(\frac{1}{\sqrt{pt}}\right).
\]
As noted above, instantiating $C_{\mathrm{out}}$ with the $(1 - \Theta(\varepsilon), r)$-subspace design code of~\cite{GGH26} guarantees $p = \Omega(\varepsilon)$, while its large constant alphabet is absorbed into the free left degree $d$. Taking $t = \Theta(1/(p\varepsilon^2)) = O(\varepsilon^{-3})$ makes the error term $O(\varepsilon)$, yielding a nonzero subspace $T \subseteq V$ with $\E_i \dim(W_i \cap T) \ge (1 - R - \varepsilon)\dim T$. By duality~\cite{GGH26}, this certifies that $C_{\mathrm{AEL}}$ is an $(R+\varepsilon, r)$-subspace design code with alphabet dimension
\[
  m \;=\; s t \;=\; O\!\left(\frac{r}{\varepsilon}\right)\cdot O\!\left(\frac{1}{\varepsilon^3}\right) \;=\; O\!\left(\frac{r}{\varepsilon^4}\right).
\]

In Appendix~\ref{app:tanner}, replacing the GGH outer code with an expander Tanner code avoids the extra $1/\varepsilon$ factor from $p = \Omega(\varepsilon)$, reducing the right degree to $t = O(\varepsilon^{-2})$ and the output alphabet dimension to $m = O(r/\varepsilon^3)$.

%% file: sections/02_prelim.tex
\section{Preliminaries}\label{sec:prelim}

Throughout, $\F_q$ denotes the finite field of prime-power order $q$; all vector spaces are finite-dimensional over $\F_q$, and all dimensions, ranks, and duals are taken over $\F_q$. We write $[n] = \{1, \ldots, n\}$, $x_+ = \max\{x, 0\}$, and $\Sub(V)$ for the set of $\F_q$-linear subspaces of $V$ (with $U \subseteq V$ and $U \subsetneq V$ denoting subspaces and proper subspaces). Boldface letters (such as $\mathbf{X}, \mathbf{U}, \mathbf{S}$) denote random objects, $\mathbf{1}_E$ denotes the indicator of $E$, and expectations $\E_i, \E_j, \E_e$ denote uniform averages over the indicated finite sets (counting multiplicities on multigraphs). For fixed coding parameters, an \emph{explicit} code family admits deterministic $\operatorname{poly}(n)$-time construction of an injective encoder (a generator matrix in the additive case) and $\operatorname{poly}(n)$-time encoding, following finite parameter-dependent preprocessing.

\subsection{Dual spaces}\label{sec:prelim-dual}

Following~\cite[Section~2.1]{GGH26}, let $A$ be a finite-dimensional $\F_q$-vector space and let $A^*$ be its dual space of linear functionals $\psi : A \to \F_q$. For a subspace $U \subseteq A$ and a dual subspace $W \subseteq A^*$, define the \emph{annihilator} of $U$ and the \emph{joint kernel} of $W$ by
\[
  U^\perp \;:=\; \{\psi \in A^* : \psi(x) = 0 \text{ for all } x \in U\},
  \qquad
  W^\circ \;:=\; \{x \in A : \psi(x) = 0 \text{ for all } \psi \in W\}.
\]
They satisfy $(U^\perp)^\circ = U$, $(W^\circ)^\perp = W$, and $\dim U^\perp = \dim A - \dim U$, $\dim W^\circ = \dim A - \dim W$. For any linear map $\varphi : A \to B$, its \emph{row space} is $\im \varphi^* \subseteq A^*$ (where $\varphi^* : B^* \to A^*$ is the dual map), which satisfies $\im \varphi^* = (\ker \varphi)^\perp$ and $\dim \im \varphi^* = \rank \varphi$. A tuple $(V_1, \ldots, V_n) \in \Sub(V)^n$ is called a \emph{local profile} in $V$.

\subsection{Additive codes and subspace designs}\label{sec:prelim-sd}

A code $C \subseteq \Sigma^n$ over a finite alphabet $\Sigma$ ($|\Sigma| \ge 2$) has \emph{rate} $R(C) = \frac{\log|C|}{n\log|\Sigma|}$. The \emph{relative Hamming distance} between $x, x' \in \Sigma^n$ is $\Delta(x, x') = \frac{1}{n}|\{i \in [n] : x_i \ne x'_i\}|$.

An \emph{$\F_q$-additive code} over $\Sigma = \F_q^m$ is an $\F_q$-linear subspace $C \subseteq (\F_q^m)^n$, specified by an injective $\F_q$-linear encoder $\Enc = (\Enc_1, \ldots, \Enc_n) : \F_q^K \to (\F_q^m)^n$. We call $m$ the \emph{alphabet dimension} and $Q = q^m$ the \emph{alphabet size}; the rate of $C$ is $K/(mn)$.

\begin{definition}[Subspace design code~{\cite{BCDZ26b,GGH26}}]\label{def:sd}
Let $r \ge 1$ and $0 \le \tau \le 1$. An $\F_q$-additive code $C \subseteq (\F_q^m)^n$ with injective encoder $\Enc = (\Enc_1, \ldots, \Enc_n) : \F_q^K \to (\F_q^m)^n$ is a \emph{$(\tau, r)$-subspace design code} if every subspace $A \subseteq \F_q^K$ of dimension at most $r$ satisfies
\begin{equation}\label{eq:design}
  \frac{1}{n}\sum_{i=1}^n \dim(A \cap \ker \Enc_i) \;\le\; \tau \dim A,
\end{equation}
or equivalently $\E_{i \in [n]} \rank(\Enc_i|_A) \ge (1 - \tau)\dim A$.
\end{definition}

Taking $\dim A = 1$ shows that a $(\tau, 1)$-subspace design code is precisely a code of relative distance at least $1 - \tau$, so the Singleton bound forces $\tau \ge R - 1/n$; we therefore target $\tau \le R + \varepsilon$. Moreover, since each coordinate imposes at most $m$ linear constraints on any $r$-dimensional subspace $A$, rank--nullity gives $m \ge (1 - \tau)r$ whenever $\dim C \ge r$.

To verify~\eqref{eq:design}, it suffices to exhibit a single nonzero dual subspace $T \subseteq A^*$ with large average intersection with the output row spaces.

\begin{lemma}[Dual witness characterization~{\cite[Lemma~3.6]{GGH26}}]\label{lem:dual-witness}
Let $C \subseteq (\F_q^m)^n$ be an $\F_q$-additive code with coordinate projections $\Enc_i : C \to \F_q^m$, let $r \ge 1$, and let $0 \le \tau \le 1$. Then $C$ is a $(\tau, r)$-subspace design code if and only if for every nonzero subspace $A \subseteq C$ of dimension at most $r$, writing $W_i := \im((\Enc_i|_A)^*) = (A \cap \ker \Enc_i)^\perp \subseteq A^*$, there exists a nonzero subspace $T \subseteq A^*$ such that
\begin{equation}\label{eq:dual-witness}
  \E_{i \in [n]} \dim(T \cap W_i) \;\ge\; (1 - \tau)\dim T.
\end{equation}
\end{lemma}

Our main-body construction uses the explicit constant-alphabet subspace design codes of~\cite{GGH26} as a high-rate outer code.

\begin{theorem}[High-rate constant-alphabet subspace design codes~{\cite[Theorem~1.1]{GGH26}}]\label{thm:ggh}
For every prime power $q$, integer $r \ge 1$, rate $0 < R_0 < 1$, and gap $0 < \varepsilon_0 < 1 - R_0$, there is a constant integer $k_0 = k_0(q, r, R_0, \varepsilon_0)$ such that for every sufficiently large $N$, there is an explicit $\F_q$-additive $(R_0 + \varepsilon_0, r)$-subspace design code $C \subseteq (\F_q^{k_0})^N$ of rate at least $R_0$.
\end{theorem}

\subsection{Spectral expanders}\label{sec:prelim-exp}

Let $H = (V, E)$ be a $D$-regular undirected graph, and let $A_H \in \mathbb{R}^{V \times V}$ be its normalized adjacency matrix, with real eigenvalues $1 = \lambda_1 \ge \lambda_2 \ge \cdots \ge \lambda_{|V|} \ge -1$. We say that $H$ is a \emph{$\nu$-spectral expander} if $\max\{|\lambda_2|, |\lambda_{|V|}|\} \le \nu$.

\begin{lemma}[Expander mixing inequality]\label{lem:expander-mixing}
Let $H = (V, E)$ be a $D$-regular $\nu$-spectral expander. For a uniformly random directed edge $(x, y)$ of $H$ and any $f, g : V \to \mathbb{R}$,
\[
  \bigl|\E_{(x, y)}[f(x)g(y)] - (\E_x f(x))(\E_y g(y))\bigr| \;\le\; \nu\sqrt{\Var(f)\Var(g)},
  \qquad
  \Var(A_H f) \;\le\; \nu^2 \Var(f).
\]
\end{lemma}
\begin{proof}
Write $f_0 = f - \E f$ and $g_0 = g - \E g$; both are orthogonal to the all-ones eigenvector of $A_H$, so $\|A_H f_0\|_2 \le \nu\|f_0\|_2$ and $\|A_H g_0\|_2 \le \nu\|g_0\|_2$. Regularity gives $\E(A_H f) = \E f$ and $\E_{(x, y)}[f(x)g(y)] - (\E f)(\E g) = |V|^{-1} f_0^{\top} A_H g_0$, whence both bounds follow by Cauchy--Schwarz.
\end{proof}

\begin{theorem}[Explicit expanders~{\cite{Alo21}}]\label{thm:alon-expanders}
For every $\nu > 0$, there exists an even integer $D = O(1/\nu^2)$ such that for every sufficiently large $N$, a simple $D$-regular $\nu$-spectral expander on $N$ vertices can be constructed in deterministic $\operatorname{poly}(N)$ time.
\end{theorem}

\subsection{The biregular AEL construction}\label{sec:prelim-ael}

A bipartite multigraph $G = (V_{\mathrm{L}}, V_{\mathrm{R}}, E)$ is \emph{$(d, t)$-biregular} if every left vertex has degree $d$ and every right vertex has degree $t$, so $|V_{\mathrm{L}}| d = |V_{\mathrm{R}}| t$. Let $\partial(v)$ denote the multiset of edges incident to $v$, and write $e_{\mathrm{L}} \in V_{\mathrm{L}}$ and $e_{\mathrm{R}} \in V_{\mathrm{R}}$ for the endpoints of $e \in E$.

\begin{definition}[Biregular AEL construction~{\cite{AEL95}}]\label{def:ael}
Let $G = (V_{\mathrm{L}}, V_{\mathrm{R}}, E)$ be a $(d, t)$-biregular multigraph with $|V_{\mathrm{L}}| = N$ and $|V_{\mathrm{R}}| = n$, equipped with a fixed ordering of incident edges at every vertex. Given injective $\F_q$-linear encoders $\EncOut : \F_q^K \to (\F_q^k)^N$ (rate $R_{\mathrm{out}} = K/(kN)$) and $\EncIn : \F_q^k \to (\F_q^s)^d$ (rate $R_{\mathrm{in}} = k/(sd)$), the \emph{AEL encoder} $\EncAEL = (\EncAELC{1}, \ldots, \EncAELC{n}) : \F_q^K \to (\F_q^{st})^n$ maps a message $x \in \F_q^K$ in three steps:
\begin{enumerate}
  \item \emph{Outer encoding.} Compute $\EncOut(x)$ and assign $\EncOutC{j}(x) \in \F_q^k$ to each left vertex $j \in V_{\mathrm{L}}$.
  \item \emph{Inner encoding.} At each $j \in V_{\mathrm{L}}$, compute $\EncIn(\EncOutC{j}(x)) \in (\F_q^s)^d$ and place its $\ell$-th symbol $\EncInC{\ell}(\EncOutC{j}(x)) \in \F_q^s$ on the $\ell$-th edge incident to $j$ ($\ell \in [d]$).
  \item \emph{Regrouping.} Each $i \in V_{\mathrm{R}}$ collects the $t$ symbols on its incident edges in their fixed order to form $\EncAELC{i}(x) \in \F_q^{st}$.
\end{enumerate}
\end{definition}

Because regrouping merely permutes the $Nd = nt$ edge symbols, $\EncAEL$ is injective with output alphabet dimension and rate
\begin{equation}\label{eq:prelim-ael-params}
  m \;=\; st,
  \qquad\qquad
  R(\im \EncAEL) \;=\; \frac{K}{mn} \;=\; R_{\mathrm{out}} R_{\mathrm{in}}.
\end{equation}

%% file: sections/03_sampling.tex
\section{  Sampling Subspaces}\label{rk:section}

In this section we prove the bounds for sampling subspaces used in our AEL analysis.

\subsection{Balanced independent sampling}\label{sec:balanced-iid}

\begin{definition}[Balanced subspace distribution]\label{def:balanced-law}
Let $V$ be an $\F_q$-vector space of dimension $a \ge 1$. A distribution $\mu$ on $\Sub(V)$ with mean rank density $p := \E_{\mathbf{U}\sim\mu}[\dim \mathbf{U}]/a$ is \emph{balanced} if
\begin{equation}\label{rk:balance}
  \E_{\mathbf{U}\sim\mu}[\dim(\mathbf{U}\cap S)] \;\le\; p\dim S
  \qquad\text{for every deterministic subspace } S\in\Sub(V).
\end{equation}
\end{definition}

\begin{definition}[Sampling excess]\label{def:phi}
Let $V$ be an $\F_q$-vector space of dimension $a \ge 1$ and let $t \ge 1$ be an integer. For any $p\in[0,1]$ and subspaces $U_1,\ldots,U_t\in\Sub(V)$, define the \emph{sampling excess}
\begin{equation}\label{rk:phi-def}
  \Phi_p(U_1,\ldots,U_t) \;:=\; \frac{1}{a}\max_{W\in\Sub(V)}\left(\frac{1}{t}\sum_{j=1}^t \dim(U_j\cap W) - p\dim W\right).
\end{equation}
\end{definition}

For an integer $t \ge 1$ and $p\in[0,1]$, write $D_t(p) := \frac{1}{t}\E(\mathbf{X} - tp)_+$ where $\mathbf{X}\sim\Bin(t,p)$.

\begin{lemma}[Dimension-free adaptive sampling]\label{rk:sharp}
Let $V$ be an $\F_q$-vector space of dimension $a \ge 1$, and let $\mathbf{U}_1,\ldots,\mathbf{U}_t\in\Sub(V)$ be independent random subspaces drawn from a balanced distribution $\mu$ of density $p\in[0,1]$. Then
\begin{equation}\label{rk:iidbalanced}
  \E\Phi_p(\mathbf{U}_1,\ldots,\mathbf{U}_t)
  \;\le\; D_t(p)
  \;\le\; \frac{1}{2}\sqrt{\frac{p(1-p)}{t}}.
\end{equation}
Moreover, the first inequality is sharp for every $a,t,p$.\footnote{The proof extends verbatim to any finite-rank modular lattice.}
\end{lemma}

The proof avoids enumerating test subspaces $W \in \Sub(V)$. Instead, it merges the samples into a single descending chain that dominates their intersections with every test subspace simultaneously.

\begin{claim}[Inserting a subspace into a chain]\label{cl:chain}
Let $j \ge 0$, let $V = S_0 \supseteq S_1 \supseteq \cdots \supseteq S_j \supseteq S_{j+1} = \{0\}$ be a descending chain of subspaces of $V$, and let $U\subseteq V$. Define
\[
  S'_\iota \;:=\; S_\iota + (U\cap S_{\iota-1})
  \qquad (\iota = 1,\ldots,j+1).
\]
Then $S'_1 \supseteq \cdots \supseteq S'_{j+1}$ is descending, and:
\begin{enumerate}
\item For every $\iota\in[j+1]$,
\begin{equation}\label{rk:chain-inc}
  \dim S'_\iota - \dim S_\iota \;=\; \dim(U\cap S_{\iota-1}) - \dim(U\cap S_\iota).
\end{equation}
\item For every test subspace $W\subseteq V$,
\begin{equation}\label{rk:chain-mod}
  \sum_{\iota=1}^{j+1}\dim(S'_\iota\cap W) \;\ge\; \sum_{\iota=1}^j \dim(S_\iota\cap W) + \dim(U\cap W).
\end{equation}
\end{enumerate}
\end{claim}
\begin{proof}
For each $1\le \iota\le j$, both $S_{\iota+1}$ and $U\cap S_\iota$ lie in $S_\iota$, so
\[
  S'_{\iota+1} \;=\; S_{\iota+1} + (U\cap S_\iota) \;\subseteq\; S_\iota \;\subseteq\; S_\iota + (U\cap S_{\iota-1}) \;=\; S'_\iota,
\]
showing that $S'_1\supseteq\cdots\supseteq S'_{j+1}$ is descending.

Because $S_\iota\subseteq S_{\iota-1}$, the intersection of the two summands in $S'_\iota = S_\iota + (U\cap S_{\iota-1})$ is $S_\iota\cap(U\cap S_{\iota-1}) = U\cap S_\iota$. The Grassmann dimension identity therefore gives~\eqref{rk:chain-inc}.

Similarly, for any $W\subseteq V$ and $\iota\in[j+1]$, we have
\[
  (S_\iota\cap W) + (U\cap S_{\iota-1}\cap W) \;\subseteq\; \bigl(S_\iota + (U\cap S_{\iota-1})\bigr)\cap W \;=\; S'_\iota\cap W,
\]
while the intersection of the two summands on the left is $U\cap S_\iota\cap W$. By the Grassmann identity,
\[
  \dim(S'_\iota\cap W) - \dim(S_\iota\cap W)
  \;\ge\; \dim(U\cap S_{\iota-1}\cap W) - \dim(U\cap S_\iota\cap W).
\]
Summing over $\iota = 1,\ldots,j+1$ telescopes the right-hand side to $\dim(U\cap S_0\cap W) - \dim(U\cap S_{j+1}\cap W) = \dim(U\cap W)$, and $S_{j+1} = \{0\}$ yields~\eqref{rk:chain-mod}.
\end{proof}

\begin{proof}[Proof of Lemma~\ref{rk:sharp}]
\emph{Step 1: Reduction to a descending chain.}
Define subspaces $\mathbf{S}_\iota^{(j)}\subseteq V$ recursively for $j = 0,1,\ldots,t$ by setting $\mathbf{S}_0^{(j)} := V$, $\mathbf{S}_\iota^{(j)} := \{0\}$ for all $\iota > j$, and
\[
  \mathbf{S}_\iota^{(j+1)} \;:=\; \mathbf{S}_\iota^{(j)} + \bigl(\mathbf{U}_{j+1}\cap \mathbf{S}_{\iota-1}^{(j)}\bigr)
  \qquad (1\le \iota\le j+1).
\]
By Claim~\ref{cl:chain}, each chain $\mathbf{S}_1^{(j)}\supseteq\cdots\supseteq\mathbf{S}_j^{(j)}$ is descending. For each $j\in\{0,\ldots,t\}$ and integer $k\ge 0$, define the tail dimension
\[
  \mathbf{H}_j(k) \;:=\; \sum_{\iota > k} \dim \mathbf{S}_\iota^{(j)}.
\]
Applying Claim~\ref{cl:chain}(2) iteratively over $j=1,\ldots,t$ gives $\sum_{j=1}^t\dim(\mathbf{U}_j\cap W) \le \sum_{\iota=1}^t\dim(\mathbf{S}_\iota^{(t)}\cap W)$ for every $W\in\Sub(V)$. For any integer $k\in\{0,\ldots,t\}$, bounding the first $k$ terms by $\dim W$ and the remaining terms by $\dim\mathbf{S}_\iota^{(t)}$ yields
\[
  \sum_{j=1}^t\dim(\mathbf{U}_j\cap W)
  \;\le\; \sum_{\iota=1}^k \dim(\mathbf{S}_\iota^{(t)}\cap W) + \sum_{\iota > k} \dim(\mathbf{S}_\iota^{(t)}\cap W)
  \;\le\; k\dim W + \mathbf{H}_t(k).
\]
Rearranging, taking the maximum over $W\in\Sub(V)$, and dividing by $at$ gives
\begin{equation}\label{rk:phi-tail}
  \Phi_{k/t}(\mathbf{U}_1,\ldots,\mathbf{U}_t) \;\le\; \frac{1}{at}\,\mathbf{H}_t(k)
  \qquad (k = 0,1,\ldots,t).
\end{equation}

\emph{Step 2: Binomial tail bound.}
We track how $\mathbf{H}_j(k)$ grows when $\mathbf{U}_{j+1}$ is inserted. For any $j\in\{0,\ldots,t-1\}$ and $k\ge 0$, applying Claim~\ref{cl:chain}(1) to each increment $\dim\mathbf{S}_\iota^{(j+1)} - \dim\mathbf{S}_\iota^{(j)}$ and summing over $\iota = k+1,\ldots,j+1$ yields a telescoping sum (using $\mathbf{S}_{j+1}^{(j)} = \{0\}$):
\[
  \mathbf{H}_{j+1}(k) - \mathbf{H}_j(k)
  \;=\; \sum_{\iota=k+1}^{j+1} \Bigl(\dim\bigl(\mathbf{U}_{j+1}\cap\mathbf{S}_{\iota-1}^{(j)}\bigr) - \dim\bigl(\mathbf{U}_{j+1}\cap\mathbf{S}_\iota^{(j)}\bigr)\Bigr)
  \;=\; \dim\bigl(\mathbf{U}_{j+1}\cap\mathbf{S}_k^{(j)}\bigr).
\]
When $k=0$, we have $\mathbf{S}_0^{(j)} = V$, so $\mathbf{H}_{j+1}(0) - \mathbf{H}_j(0) = \dim\mathbf{U}_{j+1}$ and hence $\E\mathbf{H}_j(0) = ajp$ for all $j\ge 0$.

When $k\ge 1$, note that $\dim\mathbf{S}_k^{(j)} = \mathbf{H}_j(k-1) - \mathbf{H}_j(k)$ holds unconditionally (including when $k > j$, where both sides are $0$). Conditioning on $(\mathbf{U}_1,\ldots,\mathbf{U}_j)$ fixes $\mathbf{S}_k^{(j)}$, so applying the balance condition~\eqref{rk:balance} to the independent draw $\mathbf{U}_{j+1}$ gives
\begin{align*}
  \E\bigl[\mathbf{H}_{j+1}(k) - \mathbf{H}_j(k) \mid \mathbf{U}_1,\ldots,\mathbf{U}_j\bigr]
  &\;=\; \E\bigl[\dim(\mathbf{U}_{j+1}\cap\mathbf{S}_k^{(j)}) \mid \mathbf{U}_1,\ldots,\mathbf{U}_j\bigr] \\
  &\;\le\; p\dim\mathbf{S}_k^{(j)}
  \;=\; p\bigl(\mathbf{H}_j(k-1) - \mathbf{H}_j(k)\bigr).
\end{align*}
Taking expectations and rearranging yields the recurrence
\begin{equation}\label{rk:tail-rec}
  \E\mathbf{H}_{j+1}(k) \;\le\; (1-p)\E\mathbf{H}_j(k) + p\E\mathbf{H}_j(k-1)
  \qquad (k\ge 1).
\end{equation}

For comparison, let $\mathbf{X}_j\sim\Bin(j,p)$ ($j=0,1,\ldots,t$), coupled via $\mathbf{X}_0 := 0$ and $\mathbf{X}_{j+1} := \mathbf{X}_j + \mathbf{B}_{j+1}$ where $\mathbf{B}_{j+1}\sim\mathrm{Bern}(p)$ is independent of $\mathbf{X}_j$. Conditioning on $\mathbf{B}_{j+1}\in\{0,1\}$ gives, for every $j\in\{0,\ldots,t-1\}$ and every integer $k\ge 1$,
\[
  \E(\mathbf{X}_{j+1} - k)_+
  \;=\; (1-p)\E(\mathbf{X}_j - k)_+ + p\E(\mathbf{X}_j - (k-1))_+.
\]
Thus $f_j(k) := a\,\E(\mathbf{X}_j - k)_+$ satisfies~\eqref{rk:tail-rec} with equality for all $k\ge 1$. Moreover, $\E\mathbf{H}_0(k) = 0 = f_0(k)$ for all $k\ge 0$, and $\E\mathbf{H}_j(0) = ajp = f_j(0)$ for all $j\ge 0$. Inducting on $j = 0,1,\ldots,t$ (simultaneously over all integers $k\ge 0$) therefore yields $\E\mathbf{H}_j(k) \le f_j(k)$, and setting $j=t$ gives $\E\mathbf{H}_t(k) \le a\,\E(\mathbf{X}-k)_+$ for $\mathbf{X}\sim\Bin(t,p)$ and every $k\in\{0,\ldots,t\}$. Combining this with~\eqref{rk:phi-tail} yields, for every integer $k\in\{0,\ldots,t\}$,
\begin{equation}\label{rk:integer-test}
  \E\Phi_{k/t}(\mathbf{U}_1,\ldots,\mathbf{U}_t) \;\le\; \frac{1}{t}\E(\mathbf{X}-k)_+ \qquad (\mathbf{X}\sim\Bin(t,p)).
\end{equation}

\emph{Step 3: Interpolation and sharpness.}
If $p = 1$, then~\eqref{rk:integer-test} at $k=t$ directly gives $\E\Phi_1 \le D_t(1) = 0$. Assume now that $p\in[0,1)$, and set $k := \lfloor tp\rfloor \in \{0,\ldots,t-1\}$ and $\theta := tp - k\in[0,1)$. Then $p = (1-\theta)\frac{k}{t} + \theta\frac{k+1}{t}$ with $k, k+1 \in \{0,\ldots,t\}$. For each fixed tuple $(U_1,\ldots,U_t)$, the map $\rho\mapsto\Phi_\rho(U_1,\ldots,U_t)$ is a pointwise maximum of affine functions of $\rho$, hence convex on $[0,1]$; taking expectations preserves convexity. Meanwhile, because $\mathbf{X}$ is integer-valued, $\rho\mapsto t^{-1}\E(\mathbf{X}-t\rho)_+$ is affine on $[k/t,(k+1)/t]$. By convexity and~\eqref{rk:integer-test},
\[
  \E\Phi_p(\mathbf{U}_1,\ldots,\mathbf{U}_t)
  \;\le\; (1-\theta)\E\Phi_{k/t} + \theta\E\Phi_{(k+1)/t}
  \;\le\; \frac{1-\theta}{t}\E(\mathbf{X}-k)_+ + \frac{\theta}{t}\E(\mathbf{X}-(k+1))_+
  \;=\; D_t(p).
\]

To verify sharpness, let $\mu$ assign $V$ with probability $p$ and $\{0\}$ with probability $1-p$; this $\mu$ is balanced of density $p$ since $\E[\dim(\mathbf{U}\cap S)] = p\dim S$ for every $S\subseteq V$. Letting $\mathbf{X}\sim\Bin(t,p)$ count the draws equal to $V$, we have
\[
  \Phi_p(\mathbf{U}_1,\ldots,\mathbf{U}_t)
  \;=\; \frac{1}{a}\max_{W\in\Sub(V)} \left(\frac{\mathbf{X}}{t} - p\right)\dim W
  \;=\; \frac{1}{t}(\mathbf{X}-tp)_+
\]
(attained at $W=V$ when $\mathbf{X}>tp$ and $W=\{0\}$ otherwise), whose expectation is $D_t(p)$. Finally, since $\E[\mathbf{X}-tp]=0$, we have $(\mathbf{X}-tp)_+ = \frac{1}{2}\bigl(|\mathbf{X}-tp| + (\mathbf{X}-tp)\bigr)$, and therefore
\[
  \E(\mathbf{X} - tp)_+ \;=\; \frac{1}{2}\E|\mathbf{X} - tp| \;\le\; \frac{1}{2}\sqrt{\Var(\mathbf{X})} \;=\; \frac{1}{2}\sqrt{tp(1-p)}. \qedhere
\]
\end{proof}

\subsection{Derandomization via spectral expanders}\label{sec:sampling-graph}

Given a $D$-regular undirected graph $H$ on $V_{\mathrm{L}}$ (with a fixed ordering of the $D$ neighbors of each vertex) and integers $t, \ell \ge 1$, define the $(\ell tD^t, t)$-biregular multigraph $G(H, t, \ell) = (V_{\mathrm{L}}, V_{\mathrm{R}}, E)$ by
\begin{equation}\label{eq:expander-bireg}
\begin{aligned}
  V_{\mathrm{R}} &:= V_{\mathrm{L}} \times [D]^t \times [\ell], \\
  E &:= \bigl\{\,\bigl(y,\, (x, j_1,\ldots,j_t, b),\, \iota\bigr) \in V_{\mathrm{L}} \times V_{\mathrm{R}} \times [t] : y \text{ is the } j_\iota\text{-th neighbor of } x \text{ in } H\,\bigr\},
\end{aligned}
\end{equation}
where $\iota\in[t]$ distinguishes parallel edges and orders $\partial(i)$ at each $i\in V_{\mathrm{R}}$. Every right vertex has degree $t$, and every left vertex $y\in V_{\mathrm{L}}$ has degree $\ell tD^t$ ($\ell$ choices of $b$, $t$ choices of $\iota$, $D$ choices of $(x,j_\iota)$ whose $j_\iota$-th neighbor is $y$, and $D^{t-1}$ choices for the remaining coordinates). For a uniformly random right vertex $(x,j_1,\ldots,j_t,b)\in V_{\mathrm{R}}$, $x\in V_{\mathrm{L}}$ is uniform and its $t$ incident left endpoints are independent uniform neighbors of $x$ in $H$.

\begin{lemma}[Balanced sampling on $G(H, t, \ell)$]\label{cor:balanced-graph}
Let $q$ be a prime power, let $r, t, \ell\ge 1$ be integers, and set $K_* := |\Sub(\F_q^r)|$. Let $H$ be a $D$-regular $\nu$-spectral expander on $V_{\mathrm{L}}$, and let $G = G(H, t, \ell) = (V_{\mathrm{L}}, V_{\mathrm{R}}, E)$ as in~\eqref{eq:expander-bireg}. Then for every $\F_q$-vector space $V$ of dimension $1\le a\le r$, every left labeling $U:V_{\mathrm{L}}\to\Sub(V)$ whose empirical distribution is balanced of density $p = \E_{j\in V_{\mathrm{L}}}[\dim U_j]/a$, and every local profile $(W_i)_{i\in V_{\mathrm{R}}}\in\Sub(V)^{V_{\mathrm{R}}}$,
\begin{equation}\label{rk:balanced-bound}
  \E_{e\in E}\frac{\dim(U_{e_{\mathrm{L}}}\cap W_{e_{\mathrm{R}}})}{a}
  \;\le\; p\,\E_{i\in V_{\mathrm{R}}}\frac{\dim W_i}{a} + \frac{1}{2}\sqrt{\frac{p}{t}} + \frac{1}{2}\nu\sqrt{K_*}.
\end{equation}
\end{lemma}
\begin{proof}
For each $x\in V_{\mathrm{L}}$, let $\mu_x$ be the distribution of $U_y$ for a uniformly random neighbor $y$ of $x$ in $H$, and let $\mu_U$ be the distribution of $U_y$ for a uniformly random $y\in V_{\mathrm{L}}$. Draw $\mathbf{U} = (\mathbf{U}_1,\ldots,\mathbf{U}_t)\sim\mu_U^{\otimes t}$ and $\mathbf{U}^{(x)} = (\mathbf{U}_1^{(x)},\ldots,\mathbf{U}_t^{(x)})\sim\mu_x^{\otimes t}$. Expanding by right vertex and maximizing over $W\in\Sub(V)$ at each $i\in V_{\mathrm{R}}$ gives
\[
  \E_{e\in E}\frac{\dim(U_{e_{\mathrm{L}}}\cap W_{e_{\mathrm{R}}})}{a} - p\,\E_{i\in V_{\mathrm{R}}}\frac{\dim W_i}{a}
  \;\le\; \E_{x\in V_{\mathrm{L}}}\E\bigl[\Phi_p(\mathbf{U}^{(x)})\bigr],
\]
where $\Phi_p$ is the sampling excess of Definition~\ref{def:phi}.

For each $S\in\Sub(V)$, $\mu_x(S)$ is the neighbor average in $H$ of $\mathbf{1}_{\{U_y = S\}}$, whose mean is $\mu_U(S)$. Applying Lemma~\ref{lem:expander-mixing} to each indicator and summing over $S\in\Sub(V)$ gives
\[
  \E_{x\in V_{\mathrm{L}}}\sum_{S\in\Sub(V)}\bigl(\mu_x(S) - \mu_U(S)\bigr)^2
  \;\le\; \nu^2\sum_{S\in\Sub(V)}\mu_U(S)\bigl(1-\mu_U(S)\bigr)
  \;\le\; \nu^2,
\]
so Cauchy--Schwarz yields
\begin{equation}\label{eq:tv-bound}
  \E_{x\in V_{\mathrm{L}}}\|\mu_x - \mu_U\|_{\mathrm{TV}}
  \;=\; \frac{1}{2}\E_{x\in V_{\mathrm{L}}}\sum_{S\in\Sub(V)}\bigl|\mu_x(S) - \mu_U(S)\bigr|
  \;\le\; \frac{1}{2}\nu\sqrt{|\Sub(V)|}
  \;\le\; \frac{1}{2}\nu\sqrt{K_*}.
\end{equation}
Couple $\mathbf{U}^{(x)}$ and $\mathbf{U}$ coordinatewise so that $\Pr[\mathbf{U}_\iota^{(x)}\ne\mathbf{U}_\iota] = \|\mu_x-\mu_U\|_{\mathrm{TV}}$ for every $\iota\in[t]$. For any $U, U'\in\Sub(V)^t$ and $W\in\Sub(V)$, each coordinate where $U_\iota\ne U'_\iota$ changes $\dim(U_\iota\cap W)$ by at most $a$, so $|\Phi_p(U) - \Phi_p(U')| \le \Delta(U, U')$. Hence
\[
  \bigl|\E[\Phi_p(\mathbf{U}^{(x)})] - \E[\Phi_p(\mathbf{U})]\bigr|
  \;\le\; \E\bigl[\Delta(\mathbf{U}^{(x)},\mathbf{U})\bigr]
  \;=\; \frac{1}{t}\sum_{\iota=1}^t \Pr\bigl[\mathbf{U}_\iota^{(x)}\ne\mathbf{U}_\iota\bigr]
  \;=\; \|\mu_x - \mu_U\|_{\mathrm{TV}}.
\]
Averaging over $x\in V_{\mathrm{L}}$ and combining~\eqref{eq:tv-bound} with Lemma~\ref{rk:sharp} yields~\eqref{rk:balanced-bound}.
\end{proof}

\subsection{Removing the balance assumption via density flags}\label{sec:density-flags}

\begin{definition}[Flags and induced subspaces]\label{def:flag}
Let $V$ be an $\F_q$-vector space of dimension $a\ge 1$. A \emph{flag} of $V$ is a strictly increasing tuple $\mathcal{F} = (T_0, T_1, \ldots, T_{|\mathcal{F}|})$ of subspaces with $\{0\} = T_0 \subsetneq T_1 \subsetneq \cdots \subsetneq T_{|\mathcal{F}|} = V$ (of length $|\mathcal{F}|\ge 1$). For each $v\in[|\mathcal{F}|]$, its $v$-th \emph{quotient space} is $V_v := T_v/T_{v-1}$ (of dimension $a_v := \dim V_v$), and the \emph{induced subspace} of any $E\subseteq V$ in $V_v$ is
\[
  \mathcal{F}_v(E) \;:=\; \bigl((E\cap T_v) + T_{v-1}\bigr)/T_{v-1} \;\subseteq\; V_v.
\]
\end{definition}

By the second isomorphism theorem, $\mathcal{F}_v(E) \cong (E\cap T_v)/(E\cap T_{v-1})$, so $\dim\mathcal{F}_v(E) = \dim(E\cap T_v) - \dim(E\cap T_{v-1})$ and telescoping over $v\in[|\mathcal{F}|]$ yields
\begin{equation}\label{rk:flag-dim}
  \dim E \;=\; \sum_{v=1}^{|\mathcal{F}|} \dim\mathcal{F}_v(E),
  \qquad\text{and in particular}\qquad
  a \;=\; \sum_{v=1}^{|\mathcal{F}|} a_v.
\end{equation}

\begin{definition}[Density flag]\label{def:density-flag}
Let $\mu$ be a distribution on $\Sub(V)$ with $\mathbf{U}\sim\mu$. A flag $\mathcal{F} = (T_0, T_1, \ldots, T_{|\mathcal{F}|})$ of $V$ is a \emph{density flag}\footnote{A density flag is the subspace-lattice analogue of the Harder--Narasimhan filtration.} of $\mu$ if:
\begin{enumerate}
\item For every $v\in[|\mathcal{F}|]$, the distribution of the induced random subspace $\mathcal{F}_v(\mathbf{U})$ is balanced on $V_v$ (Definition~\ref{def:balanced-law}).
\item The densities $p_v := \E[\dim\mathcal{F}_v(\mathbf{U})]/a_v$ are non-increasing: $p_1 \ge p_2 \ge \cdots \ge p_{|\mathcal{F}|}$.
\end{enumerate}
\end{definition}

\begin{lemma}[Existence of density flags]\label{lem:flag}
Every distribution $\mu$ on $\Sub(V)$ ($\dim V\ge 1$) admits a density flag.
\end{lemma}
\begin{proof}
Let $\mathbf{U}\sim\mu$. For any subspaces $T \subsetneq W \subseteq V$, set
\[
  p(T,W) \;:=\; \frac{\E[\dim(\mathbf{U}\cap W)] - \E[\dim(\mathbf{U}\cap T)]}{\dim W - \dim T}.
\]
For any chain $T \subsetneq S \subsetneq W$, $p(T,W)$ is a strict convex combination of $p(T,S)$ and $p(S,W)$:
\begin{equation}\label{rk:slope-avg}
  p(T,W) \;=\; \frac{\dim S - \dim T}{\dim W - \dim T}\,p(T,S) + \frac{\dim W - \dim S}{\dim W - \dim T}\,p(S,W).
\end{equation}

We build the flag $\{0\} = T_0 \subsetneq T_1 \subsetneq \cdots \subsetneq T_{|\mathcal{F}|} = V$ greedily: given $T_{v-1}\subsetneq V$, choose a subspace $T_v\subseteq V$ strictly containing $T_{v-1}$ that maximizes $p(T_{v-1}, T_v)$, and set $p_v := p(T_{v-1}, T_v)$. Since $\dim T_v > \dim T_{v-1}$, this terminates at some $T_{|\mathcal{F}|} = V$, and by $\dim\mathcal{F}_v(\mathbf{U}) = \dim(\mathbf{U}\cap T_v) - \dim(\mathbf{U}\cap T_{v-1})$ the value $p_v$ equals $\E[\dim\mathcal{F}_v(\mathbf{U})]/a_v$.

To verify that $\mathcal{F}_v(\mathbf{U})$ is balanced on $V_v$, observe that every nonzero subspace of $V_v$ has the form $S/T_{v-1}$ for some $T_{v-1}\subsetneq S\subseteq T_v$. Since $T_{v-1}\subseteq S\subseteq T_v$, the modular law gives $\bigl((\mathbf{U}\cap T_v) + T_{v-1}\bigr)\cap S = (\mathbf{U}\cap S) + T_{v-1}$, so
\[
  \dim\bigl(\mathcal{F}_v(\mathbf{U}) \cap (S/T_{v-1})\bigr)
  \;=\; \dim\bigl((\mathbf{U}\cap S) + T_{v-1}\bigr) - \dim T_{v-1}
  \;=\; \dim(\mathbf{U}\cap S) - \dim(\mathbf{U}\cap T_{v-1}).
\]
Taking expectations and invoking the maximality of $T_v$ gives
\[
  \E\bigl[\dim\bigl(\mathcal{F}_v(\mathbf{U}) \cap (S/T_{v-1})\bigr)\bigr]
  \;=\; p(T_{v-1}, S)\dim(S/T_{v-1})
  \;\le\; p_v\dim(S/T_{v-1}),
\]
so $\mathcal{F}_v(\mathbf{U})$ is balanced on $V_v$.

It remains to check that $p_{v+1}\le p_v$. For any $1\le v < |\mathcal{F}|$, applying~\eqref{rk:slope-avg} to $T_{v-1}\subsetneq T_v\subsetneq T_{v+1}$ shows that $p(T_{v-1}, T_{v+1})$ is a strict convex combination of $p_v = p(T_{v-1}, T_v)$ and $p_{v+1} = p(T_v, T_{v+1})$. If $p_{v+1} > p_v$, then $p(T_{v-1}, T_{v+1}) > p_v$, contradicting the maximality of $T_v$ at step $v$. Hence $p_{v+1}\le p_v$.
\end{proof}

\begin{lemma}[Sampling an arbitrary subspace distribution]\label{rk:general-sampling}
Let $r, t, \ell\ge 1$ and $K_* := |\Sub(\F_q^r)|$. Let $H$ be a $D$-regular $\nu$-spectral expander on $V_{\mathrm{L}}$, and let $G = G(H, t, \ell) = (V_{\mathrm{L}}, V_{\mathrm{R}}, E)$ as in~\eqref{eq:expander-bireg}. Let $V$ be an $\F_q$-vector space of dimension $1\le a\le r$, let $U:V_{\mathrm{L}}\to\Sub(V)$ be a left subspace labeling, and let $(W_i)_{i\in V_{\mathrm{R}}}\in\Sub(V)^{V_{\mathrm{R}}}$ be a local profile in $V$. Let $\mu$ be the empirical distribution of $U_j$ ($j\in V_{\mathrm{L}}$) with mean rank density $p := \E_{j\in V_{\mathrm{L}}}[\dim U_j]/a$, and let $\mathcal{F}$ be any density flag of $\mu$ with quotient dimensions $a_v$ and densities $p_v$. Then
\begin{equation}\label{rk:samplerineq}
  \E_{e\in E}\frac{\dim(U_{e_{\mathrm{L}}}\cap W_{e_{\mathrm{R}}})}{a}
  \;\le\; p\cdot\max_{\{0\}\ne T\subseteq V}\frac{\E_{i\in V_{\mathrm{R}}}\dim(W_i\cap T)}{\dim T}
          + \frac{1}{2a\sqrt{t}}\sum_{v=1}^{|\mathcal{F}|} a_v\sqrt{p_v} + \frac{1}{2}\nu\sqrt{K_*}.
\end{equation}
In particular, by Cauchy--Schwarz,
\begin{equation}\label{rk:samplerineq-cs}
  \E_{e\in E}\frac{\dim(U_{e_{\mathrm{L}}}\cap W_{e_{\mathrm{R}}})}{a}
  \;\le\; p\cdot\max_{\{0\}\ne T\subseteq V}\frac{\E_{i\in V_{\mathrm{R}}}\dim(W_i\cap T)}{\dim T}
          + \frac{1}{2}\sqrt{\frac{p}{t}} + \frac{1}{2}\nu\sqrt{K_*}.
\end{equation}
\end{lemma}
\begin{proof}
For every edge $e\in E$, the inclusion $\mathcal{F}_v(U_{e_{\mathrm{L}}}\cap W_{e_{\mathrm{R}}}) \subseteq \mathcal{F}_v(U_{e_{\mathrm{L}}})\cap \mathcal{F}_v(W_{e_{\mathrm{R}}})$ and~\eqref{rk:flag-dim} give
\[
  \dim(U_{e_{\mathrm{L}}}\cap W_{e_{\mathrm{R}}})
  \;=\; \sum_{v=1}^{|\mathcal{F}|} \dim\mathcal{F}_v(U_{e_{\mathrm{L}}}\cap W_{e_{\mathrm{R}}})
  \;\le\; \sum_{v=1}^{|\mathcal{F}|} \dim\bigl(\mathcal{F}_v(U_{e_{\mathrm{L}}})\cap \mathcal{F}_v(W_{e_{\mathrm{R}}})\bigr).
\]
For each $v\in[|\mathcal{F}|]$, the left labeling $\mathcal{F}_v\circ U$ is balanced on $V_v$ of density $p_v$ with $\dim V_v = a_v \le r$, so multiplying~\eqref{rk:balanced-bound} of Lemma~\ref{cor:balanced-graph} by $a_v$ gives
\[
  \E_{e\in E}\dim\bigl(\mathcal{F}_v(U_{e_{\mathrm{L}}})\cap \mathcal{F}_v(W_{e_{\mathrm{R}}})\bigr)
  \;\le\; p_v\,\E_{i\in V_{\mathrm{R}}}\dim\mathcal{F}_v(W_i) + a_v\left(\frac{1}{2}\sqrt{\frac{p_v}{t}} + \frac{1}{2}\nu\sqrt{K_*}\right).
\]
Summing over $v\in[|\mathcal{F}|]$ (using $\sum_{v=1}^{|\mathcal{F}|} a_v = a$) and dividing by $a$ yields
\[
  \E_{e\in E}\frac{\dim(U_{e_{\mathrm{L}}}\cap W_{e_{\mathrm{R}}})}{a}
  \;\le\; \frac{1}{a}\sum_{v=1}^{|\mathcal{F}|} p_v\,\E_{i\in V_{\mathrm{R}}}\dim\mathcal{F}_v(W_i)
          + \frac{1}{2a\sqrt{t}}\sum_{v=1}^{|\mathcal{F}|} a_v\sqrt{p_v} + \frac{1}{2}\nu\sqrt{K_*}.
\]
Set $p_{|\mathcal{F}|+1}:=0$. Substituting $\dim\mathcal{F}_v(W_i) = \dim(W_i\cap T_v) - \dim(W_i\cap T_{v-1})$ and summing by parts rewrites the first term on the right-hand side as
\[
  \frac{1}{a}\sum_{v=1}^{|\mathcal{F}|} (p_v - p_{v+1})\dim T_v \cdot \frac{\E_{i\in V_{\mathrm{R}}}\dim(W_i\cap T_v)}{\dim T_v}.
\]
Because $p_v - p_{v+1} \ge 0$ for all $v$ and $\frac{1}{a}\sum_{v=1}^{|\mathcal{F}|} (p_v - p_{v+1})\dim T_v = \frac{1}{a}\sum_{v=1}^{|\mathcal{F}|} a_v p_v = p$, this sum is at most $p\cdot\max_{\{0\}\ne T\subseteq V}\E_{i\in V_{\mathrm{R}}}\dim(W_i\cap T)/\dim T$, proving~\eqref{rk:samplerineq}.

Finally, since $\sum_v a_v = a$ and $\sum_v a_v p_v = ap$, Cauchy--Schwarz gives $\frac{1}{a}\sum_v a_v\sqrt{p_v} \le \sqrt{\frac{1}{a}\sum_v a_v p_v} = \sqrt{p}$, yielding~\eqref{rk:samplerineq-cs}.
\end{proof}

%% file: sections/04_main_proof.tex
\section{Explicit Subspace Design Codes with \texorpdfstring{$m = O(r/\varepsilon^4)$}{m = O(r / eps to the 4)}}\label{sec:main-proof}

We now prove Theorem~\ref{thm:main} but with $m = O(r/\varepsilon^4)$. 

\begin{theorem}[Linear alphabet dimension with an absolute constant]\label{thm:main-eps4}
For every prime power $q$, integer $r \ge 1$, rate $0 < R < 1$, and gap $0 < \varepsilon < 1 - R$, there exists an integer $m = O(r/\varepsilon^4)$ (with an absolute implied constant) and an explicit infinite family of $\F_q$-additive $(R+\varepsilon, r)$-subspace design codes $C \subseteq (\F_q^m)^n$ of unbounded block length and rate at least $R$.
\end{theorem}

\begin{proof}
We instantiate the three components of the biregular AEL construction (Definition~\ref{def:ael}) as follows.

\begin{itemize}
  \item \emph{Outer code $C_{\mathrm{out}}$.} Apply Theorem~\ref{thm:ggh} with rate $R_0 = 1 - \varepsilon/4$ and gap $\varepsilon_0 = \varepsilon/8$ (note $R_0 + \varepsilon_0 = 1 - \varepsilon/8 < 1$). This gives a constant $k_0 = k_0(q, r, \varepsilon)$ such that for all sufficiently large $N_0$, there is an explicit $(1 - \varepsilon/8, r)$-subspace design code $C_0 \subseteq (\F_q^{k_0})^{N_0}$ of rate at least $1 - \varepsilon/4$.

  \item \emph{Base graph $G$.} Set $K_* := |\Sub(\F_q^r)|$ and
  \[
    s \;:=\; \left\lceil \frac{32r}{\varepsilon} \right\rceil,
    \qquad
    t \;:=\; \left\lceil \frac{128}{\varepsilon^3} \right\rceil,
    \qquad
    \nu \;:=\; \frac{\varepsilon^2}{32\sqrt{K_*}}.
  \]
  By Theorem~\ref{thm:alon-expanders}, there is a constant $D = O(1/\nu^2)$ such that for every sufficiently large $N$, a $D$-regular $\nu$-spectral expander $H$ on $N$ vertices can be constructed in deterministic $O_D(N)$ time. Choose an integer $\ell \ge 1$ so that $d := \ell tD^t$ satisfies $\frac{\varepsilon}{4}sd \ge k_0$, and let $G = G(H, t, \ell) = (V_{\mathrm{L}}, V_{\mathrm{R}}, E)$ be the $(d, t)$-biregular multigraph of~\eqref{eq:expander-bireg} (with $|V_{\mathrm{L}}| = N$ and $|V_{\mathrm{R}}| = n := Nd/t$).

  \item \emph{Inner code $C_{\mathrm{in}}$.} Since the interval $[(R + \frac{\varepsilon}{4})sd,\, (R + \frac{\varepsilon}{2})sd]$ has length $\frac{\varepsilon}{4}sd \ge k_0$, it contains an integer multiple $k = b_0 k_0$ of $k_0$. Set
  \[
    R_{\mathrm{in}} \;:=\; \frac{k}{sd} \;\in\; \left[R + \frac{\varepsilon}{4},\; R + \frac{\varepsilon}{2}\right],
    \qquad
    \tau_{\mathrm{in}} \;:=\; R_{\mathrm{in}} + \frac{\varepsilon}{4} \;\le\; R + \frac{3\varepsilon}{4} \;<\; 1.
  \]
  By~\cite[Theorem~4.1]{BCDZ26b}, there exists an injective $\F_q$-linear $(\tau_{\mathrm{in}}, r)$-subspace design encoder $\EncIn : \F_q^k \to (\F_q^s)^d$. Because $q, r, k, s, d$ are independent of $N$, we find $\EncIn$ once by exhaustive search.
\end{itemize}

For every sufficiently large $N$, pack consecutive blocks of $b_0$ coordinates of $C_0 \subseteq (\F_q^{k_0})^{b_0 N}$ into single symbols of $\F_q^k$ to obtain an outer encoder $\EncOut : \F_q^K \to (\F_q^k)^N$. Packing preserves rate $R_{\mathrm{out}} \ge 1 - \varepsilon/4$ and the $(1 - \varepsilon/8, r)$-subspace design property (each packed coordinate kernel is the intersection of its $b_0$ constituent kernels). Applying Definition~\ref{def:ael} to $\EncOut$, $\EncIn$, and $G$ yields $C = \im \EncAEL \subseteq (\F_q^m)^n$ of block length $n = Nd/t$.

\paragraph{Rate and alphabet dimension.}
By Definition~\ref{def:ael} and $R + \varepsilon < 1$, the rate of $C$ satisfies
\[
  R(C) \;=\; R_{\mathrm{out}} R_{\mathrm{in}}
  \;\ge\; \left(1 - \frac{\varepsilon}{4}\right)\left(R + \frac{\varepsilon}{4}\right)
  \;=\; R + \frac{\varepsilon}{4}\left(1 - R - \frac{\varepsilon}{4}\right)
  \;>\; R,
\]
and the output alphabet dimension is
\[
  m \;=\; st \;=\; O\!\left(\frac{r}{\varepsilon}\right)\cdot O\!\left(\frac{1}{\varepsilon^3}\right) \;=\; O\!\left(\frac{r}{\varepsilon^4}\right),
\]
with an absolute implied constant.

\paragraph{Subspace design property.}
Fix any nonzero subspace $A \subseteq \F_q^K$ of dimension $a \le r$, and set $U_j := \im((\EncOutC{j}|_A)^*)$ ($j \in V_{\mathrm{L}}$) and $W_i := \im((\EncAELC{i}|_A)^*)$ ($i \in V_{\mathrm{R}}$). The $(1 - \varepsilon/8, r)$-subspace design property of $\EncOut$ gives mean rank density $p := \frac{1}{a}\E_{j \in V_{\mathrm{L}}}[\dim U_j] \ge \varepsilon/8$.

On each edge $e = (j, i) \in E$ (at position $r_e \in [d]$ of $j$), the edge symbol $\EncInC{r_e}(\EncOutC{j}(x))$ is a linear function of both $\EncOutC{j}(x)$ and $\EncAELC{i}(x)$, so its row space on $A$ lies in $U_j \cap W_i$. Averaging over edges via the $(\tau_{\mathrm{in}}, r)$-subspace design property of $\EncIn$ for the lower bound, and applying~\eqref{rk:samplerineq-cs} of Lemma~\ref{rk:general-sampling} (with Lemma~\ref{lem:flag}) for the upper bound, yields
\[
  (1 - \tau_{\mathrm{in}})p
  \;\le\; \frac{1}{a}\,\E_{e=(j,i)\in E}\dim(U_j \cap W_i)
  \;\le\; p \cdot \max_{\{0\} \ne T \subseteq A^*}\frac{\E_{i \in V_{\mathrm{R}}}\dim(W_i \cap T)}{\dim T} + \frac{1}{2}\sqrt{\frac{p}{t}} + \frac{1}{2}\nu\sqrt{K_*}.
\]
Dividing by $p \ge \varepsilon/8$ gives
\[
  \max_{\{0\} \ne T \subseteq A^*}\frac{\E_{i \in V_{\mathrm{R}}}\dim(W_i \cap T)}{\dim T}
  \;\ge\; 1 - \tau_{\mathrm{in}} - \frac{1}{2\sqrt{(\varepsilon/8)t}} - \frac{4\nu\sqrt{K_*}}{\varepsilon}
  \;\ge\; 1 - \tau_{\mathrm{in}} - \frac{\varepsilon}{4}
  \;\ge\; 1 - (R + \varepsilon).
\]
By Lemma~\ref{lem:dual-witness}, $C$ is an $(R + \varepsilon, r)$-subspace design code.

\paragraph{Construction time.}
For fixed $q, r, R, \varepsilon$, the inner encoder $\EncIn$ is found once by finite exhaustive search; constructing $C_0$, $G$, and a generator matrix for $C$ then runs in deterministic $\operatorname{poly}(n)$ time.
\end{proof}

%% file: sections/app_tanner_eps3.tex
\section{Explicit Subspace Design Codes with \texorpdfstring{$m = O(r/\varepsilon^3)$}{m = O(r / eps cubed)}}\label{app:tanner}

In Section~\ref{sec:main-proof}, the alphabet dimension $m = O(r/\varepsilon^4)$ came from dividing the sampling error $\frac{1}{2}\sqrt{p/t}$ by the outer rank density $p = \Omega(\varepsilon)$, which forced right degree $t = \Theta(1/(p\varepsilon^2)) = O(\varepsilon^{-3})$. In this appendix we eliminate the extra $1/\varepsilon$ factor by replacing the black-box GGH outer code with an expander Tanner code whose local check code is coupled with the inner encoder.

\begin{theorem}[Sharpened alphabet dimension with an absolute constant]\label{app:thm-tanner}
For every prime power $q$, integer $r \ge 1$, rate $0 < R < 1$, and gap $0 < \varepsilon < 1 - R$, there exists an integer $m = O(r/\varepsilon^3)$ (with an absolute implied constant) such that for every sufficiently large $n$, there is an explicit $\F_q$-additive $(R+\varepsilon, r)$-subspace design code $C \subseteq (\F_q^m)^n$ of rate at least $R$.
\end{theorem}

\subsection{From element frequencies to flag densities}\label{app:tanner-transfer}

To motivate the subspace transfer lemma below, consider first the subset analogue on a regular $\nu$-spectral expander $G_{\mathrm{chk}} = (V_{\mathrm{c}}, E_{\mathrm{c}})$. Label each vertex $z \in V_{\mathrm{c}}$ by a subset $Z_z \subseteq [a]$ and each edge $j = \{z, z'\} \in E_{\mathrm{c}}$ by a subset $U_j \subseteq Z_z \cap Z_{z'}$. For each $x \in [a]$, let $p_x := \Pr_j[x \in U_j]$ and $c_x := \Pr_z[x \in Z_z]$. Applying Lemma~\ref{lem:expander-mixing} to the indicator $\mathbf{1}_{\{x \in Z_z\}}$ gives
\[
  p_x \;\le\; c_x^2 + \nu c_x(1 - c_x) \;\le\; \left(c_x + \frac{\nu}{2}\right)^2,
  \qquad\text{and hence}\qquad
  \frac{1}{a}\sum_{x=1}^a \sqrt{p_x} \;\le\; \frac{1}{a}\sum_{x=1}^a c_x + \frac{\nu}{2}.
\]
Here the order of operations in~\eqref{rk:samplerineq} is crucial: if every label is the same singleton, averaging the square roots gives $1/a$, whereas taking the square root of the average (as in~\eqref{rk:samplerineq-cs}) gives $1/\sqrt{a}$.

For subspaces, a density flag plays the role of sorting elements by frequency. Given a density flag $\mathcal{P} = (P_0, P_1, \ldots, P_{|\mathcal{P}|})$ of an $a$-dimensional space $V$ with quotient dimensions $a_v := \dim(P_v/P_{v-1})$ and non-increasing densities $p_1 \ge \cdots \ge p_{|\mathcal{P}|}$ (Definitions~\ref{def:flag} and~\ref{def:density-flag}), its \emph{repeated density sequence} $(p(1), \ldots, p(a))$ is obtained by repeating each $p_v$ exactly $a_v$ times. For any $b \ge 0$, write $P_{>b}$ for the largest space $P_v$ in $\mathcal{P}$ with $p_v > b$, or $P_0 = \{0\}$ if no such $v$ exists. Because the densities are non-increasing, $\dim P_{>b} = |\{i \in [a] : p(i) > b\}|$.

We first record the expander mixing bound for a balanced (or sub-balanced) family of subspaces.

\begin{claim}[Mixing for sub-balanced subspaces]\label{cl:balanced-mix}
Let $G_{\mathrm{chk}} = (V_{\mathrm{c}}, E_{\mathrm{c}})$ be a $D_{\mathrm{c}}$-regular $\nu$-spectral expander, let $Q$ be an $\F_q$-vector space of dimension $1 \le \dim Q \le r$, and set $K_* := |\Sub(\F_q^r)|$ and $\eta := \nu\sqrt{K_*}$. Suppose $(Y_z)_{z \in V_{\mathrm{c}}} \in \Sub(Q)^{V_{\mathrm{c}}}$ satisfies $\E_{z \in V_{\mathrm{c}}}[\dim(Y_z \cap T)] \le \beta \dim T$ for every $T \in \Sub(Q)$ and some $\beta \ge 0$. Then, for a uniformly random edge $j = \{z, z'\} \in E_{\mathrm{c}}$,
\begin{equation}\label{eq:balanced-mix}
  \frac{\E_{\{z, z'\} \in E_{\mathrm{c}}}[\dim(Y_z \cap Y_{z'})]}{\dim Q}
  \;\le\; \beta(\beta + \eta).
\end{equation}
\end{claim}
\begin{proof}
For each $T \in \Sub(Q)$, set $\mu_T := \Pr_z[Y_z = T]$, $r_T := \dim T / \dim Q \in [0, 1]$, and $f_T(z) := \dim(Y_z \cap T) / \dim Q$. The hypothesis states that $\E_z[f_T(z)] \le \beta r_T$ for every $T \in \Sub(Q)$; in particular, taking $T = Q$ gives $\sum_T \mu_T r_T = \E_z[\dim Y_z]/\dim Q \le \beta$. Moreover, since $0 \le f_T(z) \le r_T$, we have $\Var(f_T) \le \E[f_T^2] \le r_T \E[f_T] \le \beta r_T^2$, while $\Var(\mathbf{1}_{\{Y_z = T\}}) \le \mu_T$.

Because $G_{\mathrm{chk}}$ is regular and $Y_z \cap Y_{z'}$ is symmetric in $(z, z')$, averaging over uniformly random undirected edges is equivalent to averaging over uniformly random directed edges $(z, z')$. Decomposing by the value of $Y_z$, applying Lemma~\ref{lem:expander-mixing} to $\mathbf{1}_{\{Y_z = T\}}$ and $f_T$ for each $T \in \Sub(Q)$, and then using Cauchy--Schwarz together with $|\Sub(Q)| \le K_*$ and $r_T^2 \le r_T$, we obtain
\begin{align*}
  \frac{\E_{(z, z')}[\dim(Y_z \cap Y_{z'})]}{\dim Q}
  &\;=\; \sum_{T \in \Sub(Q)} \E_{(z, z')}\bigl[\mathbf{1}_{\{Y_z = T\}} f_T(z')\bigr] \\
  &\;\le\; \sum_{T \in \Sub(Q)} \bigl(\mu_T \cdot \beta r_T + \nu\sqrt{\mu_T \cdot \beta r_T^2}\bigr) \\
  &\;\le\; \beta^2 + \nu\sqrt{\beta K_* \sum_{T \in \Sub(Q)} \mu_T r_T^2}
  \;\le\; \beta^2 + \nu\beta\sqrt{K_*}
  \;=\; \beta(\beta + \eta). \qedhere
\end{align*}
\end{proof}

\begin{lemma}[Comparison of flag densities]\label{lem:tanner-ranks}
Let $G_{\mathrm{chk}} = (V_{\mathrm{c}}, E_{\mathrm{c}})$ be a $D_{\mathrm{c}}$-regular $\nu$-spectral expander, let $V$ be an $\F_q$-vector space of dimension $1 \le a \le r$, and set $K_* := |\Sub(\F_q^r)|$ and $\eta := \nu\sqrt{K_*}$. Suppose $(Z_z)_{z \in V_{\mathrm{c}}}$ and $(U_j)_{j \in E_{\mathrm{c}}}$ are families of subspaces of $V$ such that $U_j \subseteq Z_z \cap Z_{z'}$ for every edge $j = \{z, z'\} \in E_{\mathrm{c}}$. Let $\mathcal{P} = (P_0, \ldots, P_{|\mathcal{P}|})$ and $\mathcal{S} = (S_0, \ldots, S_{|\mathcal{S}|})$ be density flags for the empirical distributions of $U_j$ and $Z_z$, with repeated density sequences $(p(1), \ldots, p(a))$ and $(c(1), \ldots, c(a))$, respectively. Then
\begin{equation}\label{eq:flag-comparison}
  P_{>b(b+\eta)} \;\subseteq\; S_{>b} \quad (b \ge 0),
  \qquad\text{and}\qquad
  p(i) \;\le\; c(i)\bigl(c(i) + \eta\bigr) \quad (i \in [a]).
\end{equation}
In particular,
\[
  \frac{1}{a}\sum_{i=1}^a \sqrt{p(i)} \;\le\; \frac{1}{a}\,\E_{z \in V_{\mathrm{c}}}[\dim Z_z] + \frac{\eta}{2}.
\]
\end{lemma}
\begin{proof}
Suppose for contradiction that $P_{>b(b+\eta)} \nsubseteq S_{>b}$ for some $b \ge 0$. Just as a counterexample in the subset analogue would be an element whose edge frequency exceeds $b(b+\eta)$ while its vertex frequency is at most $b$, we extract a nonzero common subquotient $Q$ on which the edge subspaces have density greater than $b(b+\eta)$ while the vertex subspaces have density at most $b$.

Let $v \ge 1$ be the smallest index such that $P_v \nsubseteq S_{>b}$, and let $h \ge 1$ be the smallest index such that $P_v \subseteq S_h$ (which exists since $S_{|\mathcal{S}|} = V$). Because $P_{>b(b+\eta)}$ is one of the spaces in $\mathcal{P}$ and is not contained in $S_{>b}$, the minimality of $v$ forces $P_v \subseteq P_{>b(b+\eta)}$, so the $v$-th density of $\mathcal{P}$ satisfies $p_v > b(b+\eta)$. Similarly, $P_v \nsubseteq S_{>b}$ means that $S_{>b}$ strictly precedes $S_h$ in $\mathcal{S}$, so $S_{>b} \subseteq S_{h-1}$ and the $h$-th density of $\mathcal{S}$ satisfies $c_h \le b$. Moreover, $P_{v-1} \subseteq S_{>b} \subseteq S_{h-1}$ by the minimality of $v$. Hence the inclusion $P_v \hookrightarrow S_h$ sends $P_{v-1}$ into $S_{h-1}$ and descends to a well-defined linear map
\[
  \varphi : P_v/P_{v-1} \longrightarrow S_h/S_{h-1},
  \qquad u + P_{v-1} \longmapsto u + S_{h-1},
\]
whose image $Q := \im\varphi$ is nonzero (since $P_v \nsubseteq S_{h-1}$ by the minimality of $h$) and satisfies $\dim Q \le \dim V \le r$.

Let $X_j := \mathcal{P}_v(U_j) \subseteq P_v/P_{v-1}$ and $Y'_z := \mathcal{S}_h(Z_z) \subseteq S_h/S_{h-1}$ be the induced subspaces (Definition~\ref{def:flag}), which are balanced of densities $p_v$ and $c_h$, respectively. Applying rank--nullity to $\varphi|_{X_j}$ and using the balance of $X_j$ on $\ker\varphi$, we obtain
\[
  \E_{j \in E_{\mathrm{c}}}[\dim\varphi(X_j)]
  \;=\; \E_j[\dim X_j] - \E_j[\dim(X_j \cap \ker\varphi)]
  \;\ge\; p_v\bigl(\dim(P_v/P_{v-1}) - \dim\ker\varphi\bigr)
  \;=\; p_v \dim Q.
\]
On the vertex side, set $Y_z := Y'_z \cap Q \subseteq Q$. By the balance of $Y'_z$, every $T \in \Sub(Q)$ satisfies $\E_z[\dim(Y_z \cap T)] = \E_z[\dim(Y'_z \cap T)] \le c_h \dim T \le b \dim T$, so Claim~\ref{cl:balanced-mix} applies to $(Y_z)_{z \in V_{\mathrm{c}}}$ on $Q$ with $\beta = b$. On each edge $j = \{z, z'\}$, every vector $u \in U_j \cap P_v$ also lies in $Z_z \cap S_h$ and $Z_{z'} \cap S_h$ (as $U_j \subseteq Z_z \cap Z_{z'}$ and $P_v \subseteq S_h$), so $\varphi(u + P_{v-1}) = u + S_{h-1}$ belongs to $(Y'_z \cap Q) \cap (Y'_{z'} \cap Q) = Y_z \cap Y_{z'}$. Since $X_j$ is spanned by $\{u + P_{v-1} : u \in U_j \cap P_v\}$, this gives $\varphi(X_j) \subseteq Y_z \cap Y_{z'}$. Claim~\ref{cl:balanced-mix} now yields
\[
  p_v \;\le\; \frac{\E_j[\dim\varphi(X_j)]}{\dim Q}
  \;\le\; \frac{\E_{\{z, z'\}}[\dim(Y_z \cap Y_{z'})]}{\dim Q}
  \;\le\; b(b + \eta),
\]
contradicting $p_v > b(b+\eta)$. This establishes the inclusion in~\eqref{eq:flag-comparison}.

For the pointwise bound, fix $i \in [a]$ and set $b := c(i)$. Because $(c(1), \ldots, c(a))$ is non-increasing, fewer than $i$ entries strictly exceed $b$, so $\dim S_{>b} < i$. By the inclusion in~\eqref{eq:flag-comparison}, $\dim P_{>b(b+\eta)} \le \dim S_{>b} < i$, which forces $p(i) \le b(b+\eta) = c(i)(c(i)+\eta)$ since $(p(1), \ldots, p(a))$ is also non-increasing. Finally, using $c(i)(c(i) + \eta) \le (c(i) + \eta/2)^2$, taking square roots, averaging over $i \in [a]$, and substituting $\sum_{i=1}^a c(i) = \E_z[\dim Z_z]$ from~\eqref{rk:flag-dim} gives $\frac{1}{a}\sum_{i=1}^a \sqrt{p(i)} \le \frac{1}{a}\E_z[\dim Z_z] + \eta/2$.
\end{proof}

\subsection{Local surplus by direct counting}\label{app:const-gadgets}

Fix $q, r, R, \varepsilon$ as in Theorem~\ref{app:thm-tanner}. Set
\[
  L \;:=\; \left\lceil \frac{4}{\varepsilon} \right\rceil,
  \qquad
  \delta \;:=\; \frac{1}{L},
  \qquad
  s \;:=\; 2(r+2)L.
\]
Since $0 < \varepsilon < 1 - R < 1$, we have $L \ge 5$ and $\delta \le \min\{\varepsilon/4, 1/5\}$. Because the open interval $(R + 2\delta, R + 3\delta)$ has length $\delta = 2/(2L)$, it contains a multiple $u$ of $1/(2L)$. Set $\tau := u + \delta$; note that $\tau < R + 4\delta \le R + \varepsilon < 1$. For any integer $d \ge L^2$, set $k := usd$ (an integer since $2Lu$ is an integer and $s = 2(r+2)L$). For a linear map $\EncIn = (\EncInC{1}, \ldots, \EncInC{d}) : \F_q^k \to (\F_q^s)^d$, define the \emph{inner design surplus} of a subspace $B \subseteq \F_q^k$ by
\begin{equation}\label{co:weight}
  \Psi(B) \;:=\; \tau \dim B - \frac{1}{d}\sum_{e=1}^d \dim(B \cap \ker\EncInC{e}).
\end{equation}
Equivalently, the average rank of $\EncInC{e}$ on $B$ is $(1 - \tau)\dim B + \Psi(B)$.

\begin{lemma}[Local surplus]\label{prop:const-gadgets}
With parameters $L, \delta, s, u, \tau, d, k$ as above ($d \ge L^2$), for every integer $D_{\mathrm{c}} \ge 1$ there exist an injective $\F_q$-linear encoder $\EncIn : \F_q^k \to (\F_q^s)^d$ and an $\F_q$-linear code $\mathcal{H} \subseteq (\F_q^k)^{D_{\mathrm{c}}}$ of codimension at most $h := \delta s d D_{\mathrm{c}} = 2(r+2)d D_{\mathrm{c}}$ such that every subspace $J \subseteq \mathcal{H}$ of dimension at most $r$ satisfies
\begin{equation}\label{co:localgain}
  \frac{1}{D_{\mathrm{c}}}\sum_{i=1}^{D_{\mathrm{c}}} \Psi(\operatorname{pr}_i J) \;\ge\; \delta \dim J,
\end{equation}
where $\operatorname{pr}_i : (\F_q^k)^{D_{\mathrm{c}}} \to \F_q^k$ denotes the $i$-th coordinate projection.
\end{lemma}
\begin{proof}
We proceed in two stages: first we choose a random inner encoder $\EncIn$ so that the number of low-rank matrices with a given surplus is sharply bounded in terms of that surplus; then, fixing such an $\EncIn$, we choose a random parity-check matrix $H$ and union-bound over all low-dimensional subspaces violating~\eqref{co:localgain}.

Write $D := D_{\mathrm{c}}$ and $A_e := \EncInC{e} \in \F_q^{s \times k}$ for $e \in [d]$. Classify each matrix $X \in \F_q^{k \times r}$ by its \emph{type} $(v, z)$, where
\[
  v \;:=\; \rank X \in \{0, 1, \ldots, r\},
  \qquad
  z \;:=\; \sum_{e=1}^d \dim(\im X \cap \ker A_e) \in \{0, 1, \ldots, dv\}.
\]
The type $(v, z)$ determines the surplus of $\im X$ via $\psi_{v,z} := \Psi(\im X) = \tau v - z/d$. Let $N_{v,z}$ count the matrices $X \in \F_q^{k \times r}$ of type $(v, z)$. Using Bernoulli's inequality $dv + 1 \le (d+1)^v$ and $\binom{r}{v} \ge 1$, the total number of possible types is
\[
  T \;=\; \sum_{v=0}^r (dv + 1)
  \;\le\; \sum_{v=0}^r \binom{r}{v}(d + 1)^v
  \;=\; (d + 2)^r
  \;<\; q^{r\delta d},
\]
where the strict inequality holds because $d \ge L^2 \ge 25$ implies $d + 2 < 2^{\sqrt{d}} \le q^{\sqrt{d}}$ and $\sqrt{d} \le d/L = \delta d$.

\paragraph{Choosing $\EncIn$.}
Sample $A_1, \ldots, A_d \in \F_q^{s \times k}$ independently and uniformly at random. Fix a matrix $X \in \F_q^{k \times r}$ of rank $v \in [r]$ and a tuple of per-coordinate losses $(j_1, \ldots, j_d) \in \{0, \ldots, v\}^d$ summing to $z$. At coordinate $e \in [d]$, the event $\dim(\im X \cap \ker A_e) \ge j_e$ requires $A_e$ to annihilate some linearly independent $j_e$-tuple in the $v$-dimensional space $\im X$. There are at most $q^{v j_e}$ such tuples, and for any fixed linearly independent $j_e$-tuple $(w_1, \ldots, w_{j_e})$, the images $A_e w_1, \ldots, A_e w_{j_e}$ are independent and uniform in $\F_q^s$, so they all vanish with probability $q^{-s j_e}$. By a union bound and $v \le r$,
\[
  \Pr\bigl[\dim(\im X \cap \ker A_e) \ge j_e\bigr]
  \;\le\; q^{-(s-v)j_e}
  \;\le\; q^{-(s-r)j_e}.
\]
By independence across $e \in [d]$, any fixed loss tuple summing to $z$ occurs with probability at most $q^{-(s-r)z}$.

There are at most $(v+1)^d$ loss tuples summing to $z$. Moreover, every rank-$v$ matrix $X \in \F_q^{k \times r}$ factors as $X = YZ$ with $Y \in \F_q^{k \times v}$ and $Z \in \F_q^{v \times r}$, so at most $q^{(k+r)v}$ matrices have rank $v$. Summing over all such matrices and loss tuples gives, for every type $(v, z)$ with $v \ge 1$,
\[
  \E[N_{v,z}] \;\le\; q^{(k+r)v}(v+1)^d q^{-(s-r)z}
  \;\le\; q^{(s-r)d\psi_{v,z} - r\delta d}.
\]
To see the second inequality, note that $(v+1)^d \le q^{dv}$ (as $v + 1 \le 2^v \le q^v$ for $v \ge 1$) and $(s-r)d\psi_{v,z} = (s-r)\tau d v - (s-r)z$. Substituting $k = usd$ and $s(\tau - u) = s\delta = 2r + 4$, the gap between the two exponents of $q$ is
\[
  \bigl((s-r)\tau d - k - r - d\bigr)v
  \;=\; \bigl((2r + 3 - r\tau)d - r\bigr)v
  \;>\; (r + 3)d - r
  \;=\; r(d - 1) + 3d
  \;>\; r\delta d,
\]
using $\tau < 1$, $v \ge 1$, and $(1 - \delta)d \ge \frac{4}{5}\cdot 25 = 20 > 1$.

For $(v, z) = (0, 0)$, the bound $N_{0,0} = 1 = q^{(s-r)d\psi_{0,0}}$ holds deterministically. Applying Markov's inequality to each of the $T - 1$ remaining types with $v \ge 1$ and taking a union bound shows that, with probability at least $1 - (T - 1)q^{-r\delta d} > 1 - T q^{-r\delta d} > 0$,
\[
  N_{v,z} \;\le\; q^{(s-r)d\psi_{v,z}} \qquad\text{for every type }(v, z).
\]
Fix such an encoder $\EncIn$. It is automatically injective: any nonzero vector $x \in \ker\EncIn$ would yield a rank-$1$ matrix $X = (x, 0, \ldots, 0)$ of type $(1, d)$ and hence $N_{1,d} \ge 1$, contradicting $N_{1,d} \le q^{(s-r)d(\tau - 1)} < 1$ (since $s > r$ and $\tau < 1$).

\paragraph{Choosing $\mathcal{H}$.}
Sample a parity-check matrix $H \in \F_q^{h \times kD}$ uniformly at random and set $\mathcal{H} := \ker H \subseteq (\F_q^k)^D$, which has codimension at most $h$. Represent each nonzero subspace $J \subseteq (\F_q^k)^D$ of dimension $a \in [r]$ by a matrix $M \in \F_q^{kD \times r}$ whose first $a$ columns form a basis of $J$ and whose remaining $r - a$ columns are zero. Partitioning the rows of $M$ into $D$ consecutive blocks $X_1, \ldots, X_D \in \F_q^{k \times r}$ gives $\operatorname{pr}_i J = \im X_i$ for each $i \in [D]$.

Fix a sequence of $D$ types $((v_1, z_1), \ldots, (v_D, z_D))$ with total surplus $S := \sum_{i=1}^D \psi_{v_i, z_i}$. At most $\prod_{i=1}^D N_{v_i, z_i} \le q^{(s-r)dS}$ matrices $M$ have blocks of these types. On the other hand, for any fixed $a$-dimensional subspace $J$ ($a \ge 1$), the $h$ rows of $H$ are independent uniform linear functionals on $(\F_q^k)^D$, each vanishing on $J$ with probability $q^{-a}$, so $\Pr[J \subseteq \ker H] = q^{-ha} = q^{-\delta s d D a}$. If $J$ violates~\eqref{co:localgain}, then $S = \sum_{i=1}^D \Psi(\operatorname{pr}_i J) < \delta D a$; splitting $s = (s - r) + r$ and using $a \ge 1$ gives
\[
  \delta s d D a
  \;=\; (s - r)d \cdot \delta D a + r\delta d D a
  \;>\; (s - r)d S + r\delta d D,
\]
so $\Pr[J \subseteq \ker H] < q^{-(s-r)dS - r\delta d D}$. By a union bound over all matrices $M$ with this type sequence, the probability that some violating $J$ has this type sequence is at most $q^{(s-r)dS} \cdot q^{-(s-r)dS - r\delta d D} = q^{-r\delta d D}$. Summing over all $T^D$ type sequences gives an overall failure probability of at most $(T q^{-r\delta d})^D < 1$. Hence some $\mathcal{H} = \ker H$ satisfies~\eqref{co:localgain} and has codimension at most $h$.
\end{proof}

\subsection{The Tanner construction}\label{app:tanner-arch}

\begin{proof}[Proof of Theorem~\ref{app:thm-tanner}]
Keep $L, \delta, s, u, \tau$ from Section~\ref{app:const-gadgets} and set $K_* := |\Sub(\F_q^r)|$,
\[
  t \;:=\; L^2,
  \qquad
  \nu \;:=\; \frac{\delta}{3\sqrt{K_*}},
  \qquad
  \nu_{\mathrm{s}} \;:=\; \frac{\delta^2}{2\sqrt{K_*}},
\]
so that $\eta := \nu\sqrt{K_*} = \delta/3$.

\paragraph{Construction.}
By Theorem~\ref{thm:alon-expanders}, there exists an even constant $D_{\mathrm{c}}$ such that for every sufficiently large $M_{\mathrm{c}}$, a $D_{\mathrm{c}}$-regular $\nu$-spectral expander $G_{\mathrm{chk}} = (V_{\mathrm{c}}, E_{\mathrm{c}})$ on $M_{\mathrm{c}}$ vertices can be constructed in deterministic $\operatorname{poly}(M_{\mathrm{c}})$ time. On its $N := D_{\mathrm{c}} M_{\mathrm{c}}/2$ edges, Theorem~\ref{thm:alon-expanders} likewise supplies a $D_{\mathrm{s}}$-regular $\nu_{\mathrm{s}}$-spectral expander $H_{\mathrm{s}}$ for an even constant $D_{\mathrm{s}}$. Let $G = G(H_{\mathrm{s}}, t, 1) = (V_{\mathrm{L}}, V_{\mathrm{R}}, E)$ be the $(d, t)$-biregular AEL multigraph of~\eqref{eq:expander-bireg} with $V_{\mathrm{L}} = E_{\mathrm{c}}$ and left degree $d := t D_{\mathrm{s}}^t \ge L^2$. Set $k := usd$, and choose an injective inner encoder $\EncIn : \F_q^k \to (\F_q^s)^d$ and a local check code $\mathcal{H} \subseteq (\F_q^k)^{D_{\mathrm{c}}}$ by Lemma~\ref{prop:const-gadgets}.

Let $C_{\mathrm{out}} \subseteq (\F_q^k)^N$ be the Tanner code~\cite{Tan81,SS96} consisting of all edge labelings $x \in (\F_q^k)^{E_{\mathrm{c}}}$ whose restriction to the $D_{\mathrm{c}}$ edges incident to each check $z \in V_{\mathrm{c}}$ (in a fixed order) lies in $\mathcal{H}$. Applying inner encoding $\EncIn$ and regrouping along $G$ (Definition~\ref{def:ael}) yields a linear isomorphism $C_{\mathrm{out}} \to C_{\mathrm{AEL}} \subseteq (\F_q^m)^{n'}$ of block length $n' := Nd/t$.

\paragraph{Rate and alphabet dimension.}
Each of the $M_{\mathrm{c}}$ checks imposes at most $h = \delta s d D_{\mathrm{c}}$ linear equations on $(\F_q^k)^N$. Using $M_{\mathrm{c}} D_{\mathrm{c}} = 2N$ and $u > R + 2\delta$, we obtain
\[
  R(C_{\mathrm{AEL}})
  \;\ge\; \frac{kN - M_{\mathrm{c}}\delta s d D_{\mathrm{c}}}{sdN}
  \;=\; u - 2\delta \;>\; R,
  \qquad\qquad
  m \;=\; st \;=\; 2(r+2)L^3 \;=\; O\!\left(\frac{r}{\varepsilon^3}\right),
\]
with an absolute implied constant.

\paragraph{Ranks at checks.}
Fix a nonzero subspace $A \subseteq C_{\mathrm{out}}$ of dimension $1 \le a \le r$. Let $\pi_j : A \to \F_q^k$ and $\rho_z : A \to (\F_q^k)^{D_{\mathrm{c}}}$ restrict codewords in $A$ to edge $j \in E_{\mathrm{c}}$ and to the $D_{\mathrm{c}}$ edges incident to check $z \in V_{\mathrm{c}}$, respectively. In $A^*$, set
\[
  U_j \;:=\; \im\pi_j^*,
  \qquad
  Z_z \;:=\; \im\rho_z^* \;=\; \sum_{j \in \partial(z)} U_j,
  \qquad
  p \;:=\; \frac{\E_{j \in E_{\mathrm{c}}}[\dim U_j]}{a},
  \qquad
  w \;:=\; \frac{\E_{z \in V_{\mathrm{c}}}[\dim Z_z]}{a}.
\]
Every edge $j = \{z, z'\} \in E_{\mathrm{c}}$ satisfies $U_j \subseteq Z_z \cap Z_{z'}$. For each check $z \in V_{\mathrm{c}}$, the local view $\rho_z(A) \subseteq \mathcal{H}$ has dimension $\dim Z_z \le r$, so~\eqref{co:localgain} gives $\frac{1}{D_{\mathrm{c}}}\sum_{j \in \partial(z)} \Psi(\pi_j(A)) \ge \delta \dim Z_z$. Averaging over $z \in V_{\mathrm{c}}$ counts each edge $j \in E_{\mathrm{c}}$ twice (since $|V_{\mathrm{c}}|D_{\mathrm{c}} = 2|E_{\mathrm{c}}|$), so dividing by $a$ yields $\sigma(A) \ge \delta w$. Together with $\Psi(\pi_j(A)) \le \tau\dim\pi_j(A) = \tau\dim U_j$ from~\eqref{co:weight}, this gives
\begin{equation}\label{eq:check-gain}
  \tau p \;\ge\; \sigma(A) \;:=\; \frac{1}{a}\,\E_{j \in E_{\mathrm{c}}}\bigl[\Psi(\pi_j(A))\bigr] \;\ge\; \delta w.
\end{equation}

Let $\mathcal{P}$ and $\mathcal{S}$ be density flags for the empirical distributions of $U_j$ and $Z_z$ (Lemma~\ref{lem:flag}), with repeated density sequences $(p(1), \ldots, p(a))$ and $(c(1), \ldots, c(a))$. To ensure that the local surplus $\delta w$ absorbs the additive $\Theta(\delta^2)$ error term in the next step, we next lower-bound $w$ by passing to the lowest-density quotient of $\mathcal{S}$, where the check row spaces become balanced.

Write $S := S_{|\mathcal{S}|-1} \subsetneq A^*$ for the penultimate space of $\mathcal{S}$, so that the final quotient $A^*/S$ has density $g := c(a)$. Set $B := S^\circ \subseteq A$; because $S \subsetneq A^*$, we have $B \ne \{0\}$ and $1 \le \dim B = \dim(A^*/S) \le r$. Since $B^\perp = (S^\circ)^\perp = S$, restricting linear functionals from $A$ to $B$ ($\lambda + S \mapsto \lambda|_B$) gives a canonical isomorphism $A^*/S \cong B^*$, under which the induced subspaces $\mathcal{S}_{|\mathcal{S}|}(Z_z) = (Z_z + S)/S$ and $\mathcal{S}_{|\mathcal{S}|}(U_j) = (U_j + S)/S$ map onto $\im((\rho_z|_B)^*)$ and $\im((\pi_j|_B)^*)$, respectively.

In particular, inside $B^*$, the check row spaces $(\im((\rho_z|_B)^*))_{z \in V_{\mathrm{c}}}$ are balanced of density $g$, and every edge $j = \{z, z'\}$ satisfies $\im((\pi_j|_B)^*) \subseteq \im((\rho_z|_B)^*) \cap \im((\rho_{z'}|_B)^*)$. Letting $p_B := \E_j[\rank(\pi_j|_B)]/\dim B$, applying~\eqref{eq:check-gain} to $B$ gives $\delta g \le \tau p_B$, while Claim~\ref{cl:balanced-mix} on $Q = B^*$ with $\beta = g$ gives $p_B \le g(g + \eta)$. Thus $\delta g \le \tau p_B \le \tau g(g + \eta)$. Since $B \subseteq C_{\mathrm{out}}$ is nonzero, some codeword in $B$ is nonzero on at least one edge and hence on its incident checks, so $g > 0$. Dividing by $\tau g$ and using $\tau < 1$ and $\eta = \delta/3$ gives $g \ge \delta/\tau - \eta > 2\delta/3$. Because $(c(1), \ldots, c(a))$ is non-increasing with average $w$ by~\eqref{rk:flag-dim}, we conclude that
\[
  w \;\ge\; c(a) \;=\; g \;\ge\; \frac{\delta}{\tau} - \eta \;>\; \delta - \frac{\delta}{3} \;=\; \frac{2\delta}{3}.
\]

\paragraph{Sampling error and subspace design property.}
By Lemma~\ref{lem:tanner-ranks} and our choices $t = \delta^{-2}$, $\eta = \delta/3$, $\nu_{\mathrm{s}}\sqrt{K_*} = \delta^2/2$, and $w > 2\delta/3$, the error term in~\eqref{rk:samplerineq} of Lemma~\ref{rk:general-sampling} is strictly dominated by $\sigma(A)$:
\[
  \frac{1}{2a\sqrt{t}}\sum_{i=1}^a \sqrt{p(i)} + \frac{1}{2}\nu_{\mathrm{s}}\sqrt{K_*}
  \;\le\; \frac{\delta}{2}\left(w + \frac{\eta}{2}\right) + \frac{\delta^2}{4}
  \;=\; \frac{\delta w}{2} + \frac{\delta^2}{3}
  \;<\; \delta w
  \;\le\; \sigma(A).
\]
For each $i \in V_{\mathrm{R}}$, let $W_i := \im((\EncAELC{i}|_A)^*) \subseteq A^*$. Consider the $\ell$-th edge $e = (j, i) \in E$ incident to $j \in V_{\mathrm{L}}$ ($\ell \in [d]$). Because the AEL edge symbol $\EncInC{\ell}(\pi_j(x))$ is a linear function of both $\pi_j(x)$ and $\EncAELC{i}(x)$, its row space on $A$ lies in $U_j \cap W_i$, so
\[
  \dim(U_j \cap W_i)
  \;\ge\; \rank(\EncInC{\ell} \circ \pi_j|_A)
  \;=\; \dim\pi_j(A) - \dim\bigl(\pi_j(A) \cap \ker\EncInC{\ell}\bigr).
\]
Averaging over the $d$ edges incident to $j$ gives $(1 - \tau)\dim\pi_j(A) + \Psi(\pi_j(A))$ by~\eqref{co:weight}; averaging over $j \in V_{\mathrm{L}}$ and dividing by $a$ yields the lower bound below, while~\eqref{rk:samplerineq} of Lemma~\ref{rk:general-sampling} (with error term at most $\sigma(A)$) yields the upper bound:
\[
  (1 - \tau)p + \sigma(A)
  \;\le\; \frac{1}{a}\,\E_{e=(j, i) \in E}\dim(U_j \cap W_i)
  \;\le\; p \cdot \max_{\{0\} \ne T \subseteq A^*} \frac{\E_{i \in V_{\mathrm{R}}}\dim(W_i \cap T)}{\dim T} + \sigma(A).
\]
Canceling $\sigma(A)$ and dividing by $p \ge \delta w / \tau > 0$ yields a nonzero dual witness $T \subseteq A^*$ with $\E_{i \in V_{\mathrm{R}}}[\dim(W_i \cap T)] \ge (1 - \tau)\dim T$. By Lemma~\ref{lem:dual-witness}, $C_{\mathrm{AEL}}$ is a $(\tau, r)$-subspace design code.

\paragraph{Block length and explicitness.}
The unpadded block length is $n' = Nd/t = B_0 M_{\mathrm{c}}$, where $B_0 := D_{\mathrm{c}} D_{\mathrm{s}}^t / 2$ is a positive integer since $D_{\mathrm{c}}$ is even. For any sufficiently large $n$, take $M_{\mathrm{c}} := \lfloor n/B_0 \rfloor$ and append $n - n' < B_0$ zero coordinates to obtain $C \subseteq (\F_q^m)^n$. This padding scales both the rate and $1 - \tau$ by $n'/n \ge 1 - B_0/n$, decreasing the rate by at most $B_0/n$ and increasing the design parameter by at most $B_0/n$; since $u - 2\delta > R$ and $\tau < R + \varepsilon$, both targets hold for all sufficiently large $n$. For fixed $q, r, R, \varepsilon$, all local parameters ($d, k, s, D_{\mathrm{c}}, h$) are constants independent of $n$, so finite exhaustive search finds $\EncIn$ and $\mathcal{H}$ by checking injectivity and~\eqref{co:localgain} in $O(1)$ time. Constructing $G_{\mathrm{chk}}$ and $H_{\mathrm{s}}$ via Theorem~\ref{thm:alon-expanders} and computing a generator matrix for $C$ by Gaussian elimination then runs in deterministic $\operatorname{poly}(n)$ time.
\end{proof}

%% file: main.bbl
\begin{thebibliography}{BCDZ26b}

\bibitem[AEL95]{AEL95}
N.~Alon, J.~Edmonds, and M.~Luby. Linear time erasure codes with nearly optimal recovery. In \emph{Proc.\ 36th FOCS}, pp.~512--519, 1995.

\bibitem[AGG26]{AGG26}
O.~Alrabiah, R.~Goyal, and V.~Guruswami. Explicit Reed--Solomon subspace designs: Optimal list and line decoding. \emph{ECCC}, TR26-262, 2026.

\bibitem[Alo21]{Alo21}
N.~Alon. Explicit expanders of every degree and size. \emph{Combinatorica}, 41(4):447--463, 2021.

\bibitem[BCC+26]{BCC+26}
J.~Brakensiek, Y.~Chen, M.~Cheraghchi, R.~Goyal, V.~Guruswami, A.~Putterman, and Z.~Zhang. Explicit subspace evasive sets via subspace designs. \emph{ECCC}, TR26-317, 2026.

\bibitem[BCDZ26a]{BCDZ26a}
J.~Brakensiek, Y.~Chen, M.~Dhar, and Z.~Zhang. Combinatorial bounds for list recovery via discrete Brascamp--Lieb inequalities. In \emph{Proc.\ 58th STOC}, pp.~365--376, 2026.

\bibitem[BCDZ26b]{BCDZ26b}
J.~Brakensiek, Y.~Chen, M.~Dhar, and Z.~Zhang. From random to explicit via subspace designs with applications to local properties and matroids. In \emph{Proc.\ 58th STOC}, pp.~619--630, 2026.

\bibitem[CZ25]{CZ25}
Y.~Chen and Z.~Zhang. Explicit folded Reed--Solomon and multiplicity codes achieve relaxed generalized Singleton bounds. In \emph{Proc.\ 57th STOC}, pp.~1--12, 2025.

\bibitem[GG26a]{GG26a}
R.~Goyal and V.~Guruswami. Optimal proximity gaps for subspace-design codes and (random) Reed--Solomon codes. In \emph{Proc.\ 58th STOC}, pp.~1558--1568, 2026.

\bibitem[GGH26]{GGH26}
R.~Goyal, V.~Guruswami, and J.-T.~Hsieh. Explicit constant-alphabet subspace design codes. In \emph{Proc.\ 67th FOCS}, 2026. Also ECCC TR26-057, arXiv:2604.15218.

\bibitem[GK16]{GK16}
V.~Guruswami and S.~Kopparty. Explicit subspace designs. \emph{Combinatorica}, 36(2):161--185, 2016.

\bibitem[GR08]{GR08}
V.~Guruswami and A.~Rudra. Explicit codes achieving list decoding capacity: Error-correction with optimal redundancy. \emph{IEEE Trans.\ Inform.\ Theory}, 54(1):135--150, 2008.

\bibitem[GX13]{GX13}
V.~Guruswami and C.~Xing. List decoding Reed--Solomon, algebraic-geometric, and Gabidulin subcodes up to the Singleton bound. In \emph{Proc.\ 45th STOC}, pp.~843--852, 2013.

\bibitem[Jer26]{Jer26}
F.~Granha Jeronimo. Explicit list-recoverable codes with nearly optimal list size at capacity. \emph{arXiv preprint arXiv:2612.22665}, 2026.

\bibitem[JMST25]{JMST25}
F.~Granha Jeronimo, T.~Mittal, S.~Srivastava, and M.~Tulsiani. Explicit codes approaching generalized Singleton bound using expanders. In \emph{Proc.\ 57th STOC}, 2025.

\bibitem[JS26a]{JS26a}
F.~Granha Jeronimo and N.~Shagrithaya. Probabilistic guarantees to explicit constructions: Local properties of linear codes. In \emph{Proc.\ 58th STOC}, pp.~806--813, 2026.

\bibitem[JS26b]{JS26b}
F.~Granha Jeronimo and N.~Shagrithaya. Subspace-design codes from LCL derandomization: A short note. \emph{ECCC}, TR26-200, 2026.

\bibitem[Liu26]{Liu26}
S.~Liu. Efficient construction of subspace design codes over constant alphabet. \emph{arXiv preprint arXiv:2610.19691}, 2026.

\bibitem[LMS25]{LMS25}
M.~Levi, J.~Mosheiff, and N.~Shagrithaya. Random Reed--Solomon codes and random linear codes are locally equivalent. In \emph{Proc.\ 66th FOCS}, pp.~2097--2131, 2025.

\bibitem[SS96]{SS96}
M.~Sipser and D.~A.~Spielman. Expander codes. \emph{IEEE Trans.\ Inform.\ Theory}, 42(6):1710--1722, 1996.

\bibitem[Tan81]{Tan81}
R.~M.~Tanner. A recursive approach to low complexity codes. \emph{IEEE Trans.\ Inform.\ Theory}, 27(5):533--547, 1981.

\end{thebibliography}
